\documentclass[preprint,12pt,nopreprintline]{elsarticle}
\usepackage{rotating}
\usepackage{amsmath}
\usepackage{setspace}
\usepackage{chngcntr}
\usepackage{siunitx}
\counterwithout{figure}{section}
\usepackage{float}
\usepackage{amssymb,amsfonts}
\usepackage{bm}
\usepackage{graphicx,epstopdf}
\graphicspath{{figures/}{arXiv/figures/}}
\usepackage{multirow}
\usepackage{booktabs}

\usepackage[caption=false]{subfig}
\usepackage{algorithm}
\usepackage{algorithmic}
\usepackage{adjustbox}
\usepackage{mathtools}
\usepackage{array}
\usepackage{placeins}
\usepackage{xcolor}
\usepackage{url}
\usepackage{makecell}
\renewcommand{\vec}[1]{\mathbf{#1}}

\newcommand{\Nr}{N_r}
\newcommand{\Nt}{N_t}

\newcommand{\br}{\bm{r}}

\newcommand{\fp}{\vec{p}}

\newcommand{\vv}{\vec{v}}
\newcommand{\fc}{\vec{c}_0}

\newcommand{\dt}{\Delta t}
\newcommand{\dx}{\Delta r}

\newcommand{\X}{\mathcal{X}}
\newcommand{\Z}{\mathcal{Z}}
\newcommand{\mN}{\mathcal{N}}
\newcommand{\D}{\vec{D}}
\newcommand{\x}{\vec{x}}
\newcommand{\z}{\vec{z}}
\newcommand{\vl}{\boldsymbol{\lambda}}

\newcommand{\weip}{w_{\fp_0}}
\newcommand{\weic}{w_{\fc}}
\newcommand{\argmin}{\mathop{\mathrm{arg\,min}}}

\begin{document}

\begin{frontmatter}
\title{Three-Dimensional Joint Estimation of Initial Pressure and Sound Speed Distributions Using Canonical Object Constraints in Photoacoustic Computed Tomography }

\author[1]{Gangwon Jeong}
\ead{gangwon@wustl.edu}
\affiliation[1]{organization={Mallinckrodt Institute of Radiology, Washington University in St. Louis},
            addressline={510 South Kingshighway Blvd},
            city={St. Louis},
            state={MO},
            postcode={63110},
            country={USA}}
\author[1,2]{Seonyeong Park}
\ead{seonyeongpark@wustl.edu}
\affiliation[2]{organization={Department of Bioengineering, University of Illinois at Urbana-Champaign},
            addressline={1406 W Green St},
            city={Urbana},
            state={IL},
            postcode={61801},
            country={USA}}
\author[3]{Richard Su}
\ead{rs@tomowave.com}
\author[3,4]{Alexander A. Oraevsky}
\ead{ao@tomowave.com}
\affiliation[3]{organization={TomoWave, Inc.},
            addressline={7505 Fannin St Suite 500},
            city={Houston},
            state={TX},
            postcode={77054},
            country={USA}}
\affiliation[4]{organization={Department of Biomedical Engineering, University of Houston},
            addressline={4302 University Dr},
            city={Houston},
            state={TX},
            postcode={77004},
            country={USA}}
\author[5]{Umberto Villa}\ead{uvilla@oden.utexas.edu}
\affiliation[5]{organization={Department of Biomedical Engineering, The University of Texas at Austin},
            addressline={107 W Dean Keeton St},
            city={Austin},
            state={TX},
            postcode={78712},
            country={USA}}
\author[1,2]{Mark A. Anastasio\corref{cor1}}
\cortext[cor1]{Corresponding author}
\ead{anastasio@wustl.edu}

\begin{abstract}
In photoacoustic computed tomography (PACT),
spatial variations in the speed of sound (SOS) cause phase aberrations in
acoustic wavefields
as they propagate through tissue.
Failure to account for these variations during reconstruction can degrade the accuracy of initial pressure (IP) estimation.
Joint reconstruction (JR)
of the IP and SOS distributions can mitigate these errors, but the associated
inverse problem is severely ill-posed.
In previous work, the authors demonstrated that canonical object constraints can stabilize JR in virtual imaging studies assuming an idealized two-dimensional acquisition.
However, the performance of constrained JR in three dimensions (3D) has
not been comprehensively evaluated. In this work, support, bound, and total variation constraints are generalized to 3D and evaluated using anatomically realistic numerical breast phantoms under a partial hemispherical detection geometry.
In virtual imaging studies, constrained 3D JR recovered the dominant spatial variations in breast SOS and yielded more accurate IP reconstructions than methods that either fixed SOS to a uniform value throughout the domain or jointly estimated IP and a uniform SOS within the breast. The IP accuracy achieved with JR was comparable to that of a reference reconstruction using the known heterogeneous SOS. In the IP image reconstructed with JR from an archived \emph{in vivo} breast PACT dataset, some vessel segments appeared more continuous than in the image obtained by jointly estimating IP and a uniform breast SOS. This example suggests
that constrained 3D JR
applied \emph{in vivo} using PACT data alone
may improve IP image quality.
\end{abstract}


\end{frontmatter}

\section{Introduction}
Photoacoustic computed tomography (PACT), also called optoacoustic tomography, combines optical excitation with tomographic ultrasound detection to provide high-resolution images of optical absorption in tissue at depths beyond the optical diffusion limit~\cite{oraevsky2014optoacoustic,wang2012photoacoustic,wang2017photoacoustic}.
Absorption of nanosecond near-infrared laser pulses by endogenous or exogenous chromophores generates an initial pressure (IP) distribution through the thermoelastic effect~\cite{oraevsky2014optoacoustic,wang2012photoacoustic,wang2017photoacoustic}.
Broadband ultrasonic transducer arrays detect the resulting acoustic waves after propagation through tissue and a coupling medium.
The IP distribution is then estimated from these measurements via tomographic reconstruction.
In principle, IP maps
reconstructed at multiple optical wavelengths can serve as the basis for estimating
chromophore concentrations and blood oxygenation for quantitative characterization of vascular function and related biomarkers~\cite{siphanto2005serial,hanahan2022hallmarks,tarvainen2024quantitative}.
As errors in the reconstructed IP maps can propagate into the estimation of these physiologically relevant quantities, accurate IP reconstruction is
essential
for reliable quantitative
PACT.

The IP reconstruction accuracy is often compromised by a mismatch between the assumed and actual speed of sound (SOS) distributions.
When imaging soft tissues, the
SOS is commonly assumed to be either
uniform throughout the imaging domain or piecewise uniform, with separate constant
values assigned to
the object and the coupling medium~\cite{huang2010investigation,wang2012simple}.
However, these simplified SOS models do not account for spatial variations in SOS within the object, leading to
errors in the estimated acoustic travel times and consequently to
phase aberrations.
Without compensation, these aberrations introduce blurring, defocusing, and geometric distortions into the reconstructed IP estimates~\cite{xu2003effects,xu2003time,yoon2012enhancement,cong2015photoacoustic}.
Acoustic reflections arising from impedance mismatches at tissue interfaces, if not properly modeled, may even give rise to spurious IP structures in the reconstructed images.
Reconstruction methods incorporating numerical models of acoustic wave propagation
can account for
acoustic heterogeneity~\cite{huang2013full},
but these approaches require knowledge of the spatial distributions of acoustic properties,
which are
generally unavailable \textit{a priori}.
In particular, the SOS distribution
can be estimated
using
adjunct ultrasound computed tomography (USCT) and subsequently incorporated into IP reconstruction~\cite{de2025image, lucka2025hybrid, dantuma2026hybrid}; however, the additional hardware required for USCT
may be difficult to integrate into existing PACT systems.

To avoid dependence on
adjunct imaging, joint reconstruction (JR) methods have been investigated in which the IP and SOS distributions are estimated simultaneously
from PACT measurements alone~\cite{zhang2006reconstruction,jiang2006spatially,stefanov2012instability,kirsch2012simultaneous,oksanen2013photoacoustic,liu2015determining,huang2016joint,matthews2018parameterized,cai2019feature,suhonen2025reconstructing}.
However,
the underlying inverse problem is severely ill-posed, and the associated optimization problem is nonconvex~\cite{stefanov2012instability}.
Nonuniqueness of the solution
or convergence to poor local minima
may lead to inaccurate estimation of IP and SOS distributions~\cite{huang2016joint}.
Previous studies have sought to improve the
stability of JR
by reducing the dimensionality of the unknown SOS distribution,
for example, through piecewise-constant parameterizations~\cite{zhang2006reconstruction,zhang2008simultaneous,matthews2018parameterized,poudel2020joint}.
Although uniqueness of the solution can be established
under additional restrictive assumptions~\cite{kian2025determination},
such reduced models may inadequately represent complex tissue heterogeneity
and may require accurate prior knowledge of tissue boundaries.
Improved conditioning of the JR problem has also been reported by increasing
measurement diversity
through multiple illuminations~\cite{suhonen2025reconstructing}, although this strategy imposes additional burden on
data acquisition, registration, and computation.
Deep learning-based approaches have also emerged for SOS correction and JR~\cite{hwang2025selfpat,li2025coordinate,hwang2026implicit}, but
their performance may
depend on the characteristics
and diversity of the training data, raising concerns about
their generalizability to unseen anatomies and imaging geometries.
Despite these advances, accurate estimation of both distributions from PACT measurements alone remains challenging, motivating
further efforts to stabilize
the inversion.

A previous study by the authors investigated a constrained optimization framework for JR based on canonical prior information about the object~\cite{jeong2025revisiting}.
Specifically, support, value-bound, and total variation (TV) norm constraints were imposed to restrict
the IP and SOS estimates to admissible sets.
In the reported two-dimensional (2D) study, large errors were observed in the IP and SOS estimates in the absence of these
constraints, whereas imposing the
constraints
markedly reduced these errors.
The constrained method remained stable in virtual imaging studies using
numerical breast phantoms (NBPs)~\cite{park2020realistic,park2023stochastic} in the presence of
measurement noise, modeling mismatch, and uncertainty in the constraint parameters.
However, this framework was validated exclusively in two dimensions,
where both acoustic propagation and the measurement geometry were confined to a single plane.
This represents a
significant limitation
because photoacoustic wave propagation in biological tissue is inherently three-dimensional (3D), and modern PACT systems increasingly utilize
detection geometries designed for volumetric imaging~\cite{yao2011photoacoustic,wanglihong2021recent}.

This work systematically investigates whether the constrained JR framework can estimate spatially varying
IP and SOS distributions in three dimensions from PACT measurements alone in a volumetric breast imaging setting, extending a preliminary study reported by the authors~\cite{jeong2026joint3d}.
To address this question, the formulation established by the authors in~\cite{jeong2025revisiting} is extended to three dimensions by incorporating a 3D
numerical model
of acoustic wave propagation.
The evaluation uses anatomically realistic 3D NBPs and a partial hemispherical detection geometry representative of breast PACT~\cite{toi2017visualization, oraevsky2018full, schoustra2023imaging}.
The first virtual imaging study compares constrained 3D JR with reconstruction methods that neglect
or strongly simplify breast SOS heterogeneity.
Reconstructions of IP obtained
using the true heterogeneous SOS distribution provide a reference for assessing the impact of errors in SOS estimation on IP reconstruction accuracy.
The second study examines the impact of
mismatch between the assumed and true
acoustic attenuation (AA) distributions on
the
IP and SOS estimation.
Normalized mean squared error quantifies reconstruction accuracy, and the Dice similarity coefficient provides a complementary measure of vessel recovery
at different
depths.
The constrained 3D JR is also applied to archived \textit{in vivo} human breast PACT data to investigate its potential to improve IP reconstruction without
adjunct SOS measurements.

The remainder of this work is organized as follows.
Definitions of the continuous and discrete PACT models are given in Section~\ref{back}.
The constrained 3D JR formulation and optimization procedure are described in
Section~\ref{method}.
The virtual imaging studies and the corresponding reconstruction results are presented in  Sections~\ref{ns} and~\ref{results}, respectively.
The application of constrained 3D JR to an archived \textit{in vivo}
human breast PACT dataset is described in Section~\ref{invivo}.
The principal findings and remaining limitations are discussed in Section~\ref{discussion}, and the conclusions are summarized in Section~\ref{conclusions}.

\section{Imaging physics in 3D PACT} \label{back}
The forward imaging models used in this work are introduced in this
section.
First, the continuous-to-discrete (CD) model for 3D PACT is formulated using
the continuous-domain acoustic wave equations and a measurement operator.
A discrete-to-discrete (DD) approximation of the CD model is then introduced as the basis for the JR formulation.

\subsection{Continuous-to-discrete imaging model}\label{back:CD}

The IP distribution to be imaged is denoted by $p_0(\br)$, where $\br\in\mathbb{R}^3$ is the spatial coordinate.
This distribution specifies the initial condition for acoustic wave propagation
through a medium characterized by the spatially varying SOS $c_0(\br)$, ambient density $\rho_0(\br)$, and AA.
In soft tissues,
AA is commonly described by a power law of the form
\begin{equation*}
\alpha(\br,\omega) = \alpha_0(\br)|\omega|^{\gamma},
\end{equation*}
where $\alpha(\br,\omega)$ is
the frequency-dependent AA coefficient, $\omega$ denotes the angular frequency, $\alpha_0(\br)$ denotes the spatially varying AA prefactor, and $\gamma$ is the power-law exponent.
The wave model uses SI units,
with SOS in \si{\metre\per\second} and pressure in \si{\pascal}. AA prefactors reported in $\mathrm{dB}\,\mathrm{MHz}^{-\gamma}\,\mathrm{cm}^{-1}$ were converted to SI units for computation~\cite{jeong2026pausct}.
In biological tissues, $\gamma$ is typically within
the range $1$--$1.5$~\cite{szabo1994time,szabo2013diagnostic}.

Photoacoustic wave propagation for $t\in(0,\infty)$ and $\br\in\mathbb{R}^3$, where $t$ denotes time, can be described by the following system of coupled first-order equations in the continuous domain~\cite{treeby2010modeling}:
\begin{align}
\label{eq:momentum}
\frac{\partial \bm{u}}{\partial t}(\br,t)
&= -\frac{1}{\rho_0(\br)}\nabla p(\br,t), \\
\label{eq:mass}
\frac{\partial \rho}{\partial t}(\br,t)
&= -\rho_0(\br)\nabla \cdot \bm{u}(\br,t), \\
\label{eq:eos}
p(\br,t)
&= c_0^2(\br)
\bigl[1-\mathcal{L}\bigr]\rho(\br,t).\end{align}
Here, $p(\br,t)$, $\bm{u}(\br,t)$, and $\rho(\br,t)$ denote acoustic pressure, particle velocity, and the acoustic density perturbation, respectively.
For $\gamma\in(0,3)$ with $\gamma\neq 1$, the loss operator $\mathcal{L}$ is defined using fractional Laplacian operators as
\begin{equation*}
\mathcal{L}
=
\tau_0(\br)\frac{\partial}{\partial t}
\left(-\nabla^2\right)^{\tfrac{\gamma-2}{2}}
+
\eta_0(\br)
\left(-\nabla^2\right)^{\tfrac{\gamma-1}{2}},
\end{equation*}
where the first and second terms account for power-law absorption and the associated dispersion, respectively.
The corresponding coefficients are
\begin{equation*}
\tau_0(\br) = -2 \alpha_0(\br)c_0(\br)^{\gamma - 1},
\qquad
\eta_0(\br) = 2 \alpha_0(\br)c_0(\br)^{\gamma}
\tan\left( \frac{\pi \gamma}{2} \right).
\end{equation*}
The initial conditions for the coupled system are given by
\begin{equation}\label{eq:ic}
p(\br,0)=p_0(\br),
\qquad
\bm{u}(\br,0)=\mathbf{0}.
\end{equation}

The resulting acoustic pressure field is measured by an ultrasonic transducer array surrounding the object.
For $k=0,\dots,\Nr-1$, the $k$-th receive element is characterized by a spatial receive sensitivity kernel $s^{[k]}(\br)$, which represents
the spatial impulse response (SIR) associated with the finite size and geometry of the element.
Here, $\Nr$ denotes the number of receive elements.
The pressure field is recorded over a finite acquisition duration $T$ and uniformly sampled at time instants $t_l=l\dt$ for $l=0,\dots,\Nt$, where $\Nt=\lfloor T/\dt\rfloor$.
The temporal response associated with the $l$-th time sample of the $k$-th receive element is described by $h^{[l,k]}(t)$,
which incorporates the electroacoustic impulse response (EIR) and the time-windowed sampling operation at $t_l$.
With these definitions, the measurements acquired from all $\Nr$ receive elements over $\Nt+1$ time samples are organized into a discrete data vector $\vec{g}\in\mathbb{R}^{(\Nt+1)\Nr}$, whose entries are given by
\begin{equation}\label{eq:characteristic}
[\vec{g}]_{k(\Nt+1)+l}
=
\int_0^T h^{[l,k]}(t)
\int_{\mathbb{R}^3} s^{[k]}(\br)\,p(\br,t)\,d\br\,dt,
\quad
\begin{array}{l}
\scriptstyle k=0,\dots,\Nr-1, \\
\scriptstyle l=0,\dots,\Nt.
\end{array}
\end{equation}
The mapping from the continuous pressure field to the discrete measurement vector can then be expressed using
the measurement operator $\mathcal{M}$ as
\begin{equation}\label{eq:M-CD}
\vec{g}=\mathcal{M}p.
\end{equation}

\subsection{Discrete-to-discrete imaging model}\label{back:DD}
A
DD
forward model is introduced to approximate the CD imaging model.
An open bounded domain $\Gamma\subset\mathbb{R}^3$ is
discretized by a 3D Cartesian grid consisting of $N=N_1N_2N_3$ grid points, where $N_m$ denotes the number of samples along the $m$-th spatial dimension for $m\in\{1,2,3\}$, corresponding to the $x$-, $y$-, and $z$-axes, respectively.
Assuming an isotropic grid spacing $\dx$, the discrete spatial coordinates are given by $\br^{[n]} = \bigl(r_1^{[n_1]}, r_2^{[n_2]}, r_3^{[n_3]}\bigr)$, where each component is defined as $r_m^{[n_m]} = r_m^{[0]} + n_m\dx$ for $n_m = 0,\dots,N_m-1$.
The lexicographical index
is defined by $n=n_1N_2N_3 + n_2N_3+n_3$ for $n=0, \dots, N-1$, and the set of all grid indices is denoted by $\mN\coloneqq\{0,\dots,N-1\}$.
Accordingly, the discrete IP and SOS
distributions, denoted by $\fp_0,\fc\in\mathbb{R}^N$, are defined elementwise as $[\fp_0]_n \coloneqq p_0(\br^{[n]})$ and $[\fc]_n \coloneqq c_0(\br^{[n]})$, respectively.
The functions $\rho_0(\br)$ and $\alpha_0(\br)$ are discretized analogously, but
their explicit notation is omitted for brevity.

Based on these discretized quantities, discrete operators for acoustic wave propagation and measurement
are defined~\cite{huang2013full}.
The discrete operator that maps $\fp_0$ to the spatiotemporal pressure field is denoted by $\vec{H}_{\fc}$.
Although the notation explicitly indicates only the dependence on $\fc$,
this operator also depends on the discrete ambient density, AA prefactor, and power-law exponent.
The CD measurement operator $\mathcal{M}$ in Eq.~\eqref{eq:M-CD} is approximated by the discrete measurement operator $\vec{M}$ that maps
the discrete pressure field
to the measured data vector $\vec{g}$.
The temporal grid used by $\vec{H}_{\fc}$ need not coincide with the acquisition time grid; $\vec{M}$ accounts for this difference through temporal interpolation.
Accordingly, the complete DD forward model can be expressed as
\begin{equation}\label{eq:DD}
\vec{g} = \vec{M}\vec{H}_{\fc}\fp_0.
\end{equation}

\section{Object-constrained JR in 3D PACT}\label{method}
The JR problem based on the DD forward model introduced in Section~\ref{back:DD} is regularized
through a constrained optimization framework.
The estimates of $\fp_0$ and $\fc$ are restricted to their respective admissible sets, $\X_{\fp_0}$ and $\X_{\fc}$, determined by prior knowledge~\cite{jeong2025revisiting}.
For $\x \coloneqq [\fp_0^{\mathsf T}, \fc^{\mathsf T}]^{\mathsf T} \in \mathbb{R}^{2N}$, the joint admissible set $\X \subset \mathbb{R}^{2N}$ is defined by
\begin{equation*}
\X \coloneqq \left\{ \x=[\fp_0^{\mathsf T},\fc^{\mathsf T}]^{\mathsf T} \in \mathbb{R}^{2N} \mid \fp_0\in\X_{\fp_0},\ \fc\in\X_{\fc} \right\}.
\end{equation*}
The resulting constrained JR problem can be expressed as
\begin{equation}\label{eq:jr-constrained}
\x^* = \arg\min_{\x}\; J(\x) \quad \text{subject to } \x\in\X.
\end{equation}
The data-fidelity term $J(\x)$, which measures the discrepancy between the measured data and the data predicted by
the DD forward model, is
defined as
\begin{equation}\label{eq:data-fidelity}
J(\x)\coloneqq
\frac{\left\|\vec{F}_{\mathrm t}\bigl(\vec{M}\vec{H}_{\fc}\fp_0-\vec{g}\bigr)\right\|_2^2}
{\left\|\vec{F}_{\mathrm t}\vec{g}\right\|_2^2},
\end{equation}
where $\vec{F}_{\mathrm t}$ is the temporal filter prescribed for the current reconstruction grid.
The denominator remains
fixed during optimization on that grid.
\par
In this work, the admissible sets $\X_{\fp_0}$ and $\X_{\fc}$ are defined based on prior information about the IP and SOS distributions of the object, including their support regions, value bounds,
and TV norms.
The definitions of these constraint sets and the corresponding optimization procedure for 3D PACT are described in the following subsections.

\subsection{Canonical object constraints for 3D JR}\label{method:object-constraint}
\subsubsection{Support and bound constraints}\label{method:supp_bound}
Let $v(\br)$ denote either $p_0(\br)$ or $c_0(\br)$,
with the corresponding finite-dimensional representation, either $\fp_0$ or $\fc$,
denoted by $\vv\in\mathbb{R}^{N}$.
A known support region $\Omega_v\subset\Gamma$ is assumed to satisfy
$
\operatorname{supp}(v-v_b)\subset\Omega_v$, where $v_b$ denotes a constant background value, so that
$v(\br)=v_b$ for $\br\in\Gamma\setminus\Omega_v$.
For the corresponding grid index set defined as
$\mN_{\vv}\coloneqq\{n\in\mN\mid \br^{[n]}\in\Omega_v\}$, the admissible set of $\vv$ associated with this support constraint is
given by
\begin{equation}\label{eq:set-S}
\X_{\vv}^{\mathrm{S}} = \left\{ \vv\in\mathbb{R}^N \mid [\vv]_n = v_b,\ \forall n\in\mN\setminus\mN_{\vv} \right\}.
\end{equation}

Furthermore, let $v_l$ and $v_u$ denote finite lower and upper bounds on $v(\br)$ over $\Omega_v$, respectively, with $v_l \le v_b \le v_u$.
The corresponding admissible set
is defined as
\begin{equation}\label{eq:set-B}
\X_{\vv}^{\mathrm{B}} = \left\{\vv\in\mathbb{R}^N \mid v_l\le[\vv]_n\le v_u,\ \forall n\in\mN_{\vv}\right\}.
\end{equation}

The admissible set of $\vv$ associated with both support and bound constraints is expressed as $\X_{\vv}^{\mathrm{SB}} = \X_{\vv}^{\mathrm{S}}\cap \X_{\vv}^{\mathrm{B}}$.

\subsubsection{TV norm constraint}\label{method:tv}
The function $v(\br)$ is assumed to have
bounded variation on $\Gamma$, so that its TV functional is finite.
The TV functional
is approximated by the finite difference of $\vv$.
The discrete gradient operators $\D_m\in\mathbb{R}^{N\times N}$ for $m\in\{1,2,3\}$ are constructed from one-dimensional forward-difference operators $\vec{F}_m\in\mathbb{R}^{N_m\times N_m}$, defined by
\begin{equation*}
[\vec{F}_m]_{i,j}=
\begin{cases}
-1/\dx & \text{if } j=i \text{ and } 0\le i\le N_m-2,\\
1/\dx  & \text{if } j=i+1 \text{ and } 0\le i\le N_m-2,\\
0      & \text{otherwise.}
\end{cases}
\end{equation*}
The operators $\D_1$, $\D_2$, and $\D_3$ are then given by
\begin{align*}
\D_1 &= \vec{F}_1 \otimes \vec{I}_{N_2} \otimes \vec{I}_{N_3}, \\
\D_2 &= \vec{I}_{N_1} \otimes \vec{F}_2 \otimes \vec{I}_{N_3}, \\
\D_3 &= \vec{I}_{N_1} \otimes \vec{I}_{N_2} \otimes \vec{F}_3,
\end{align*}
where $\vec{I}_{N_m}$ denotes the $N_m\times N_m$ identity matrix and $\otimes$ denotes the Kronecker product.
With the stacked gradient operator
$\D \coloneqq [\D_1^{\mathsf{T}}, \D_2^{\mathsf{T}}, \D_3^{\mathsf{T}}]^{\mathsf{T}} \in \mathbb{R}^{3N \times N}$, the isotropic TV norm of $\vv$ is defined as
\begin{equation}\label{eq:tvnorm}
\|\vv\|_{\mathrm{TV}} \coloneqq (\dx)^3\|\D\vv\|_{2,1} = (\dx)^3 \sum_{n=0}^{N-1}\sqrt{\sum_{m=1}^{3}([\D_m\vv]_n)^2}.
\end{equation}

The admissible set of $\vv$ associated with the TV constraint is defined as
\begin{equation}\label{eq:set-TV}
\X_{\vv}^{\mathrm{TV}}
\coloneqq \left\{\vv \in \mathbb{R}^{N} \,\middle|\, w_{\vv}\|\vv\|_{\mathrm{TV}} \le \tau_{\vv} \right\},
\end{equation}
where $\tau_{\vv}$ is a prescribed threshold and $w_{\vv}>0$ is a scalar weight introduced to balance the magnitude difference between the IP and SOS distributions~\cite{jeong2025revisiting}.

Each admissible set $\X_{\vv}$ in Eq.~\eqref{eq:jr-constrained} is then defined as $\X_{\vv} = \X_{\vv}^{\mathrm{SB}} \cap \X_{\vv}^{\mathrm{TV}}$.

\subsection{Image reconstruction}\label{method:image-recon}
An auxiliary variable is introduced as $\z \coloneqq [\z_{\fp_0}^{\mathsf{T}}, \z_{\fc}^{\mathsf{T}}]^{\mathsf{T}} \in \mathbb{R}^{6N}$, where $\z_{\fp_0}, \z_{\fc} \in \mathbb{R}^{3N}$.
The block-diagonal matrix $\vec{A}\coloneqq (\dx)^3\, \mathrm{Diag}(w_{\fp_0}\D,\allowbreak w_{\fc}\D) \in \mathbb{R}^{6N \times 2N}$ is also defined.
The constrained JR problem in Eq.~\eqref{eq:jr-constrained} can then be rewritten as
\begin{equation}\label{eq:jr-linearly-constrained}
(\x^*,\z^*) = \arg\min_{\x,\z} \; J(\x) + I_{\X^{\mathrm{SB}}}(\x) + I_{\Z}(\z)
\quad \text{subject to} \quad \vec{A}\x = \z.
\end{equation}
Here, the indicator function $I_{\mathcal{V}}(\vv)$ associated with a generic set $\mathcal{V}$ is defined as $I_{\mathcal{V}}(\vv)=0$ if $\vv\in\mathcal{V}$ and $I_{\mathcal{V}}(\vv)=\infty$ otherwise.
The feasible set $\Z$ is defined as
\begin{equation}
\Z \coloneqq \left\{ \z \in \mathbb{R}^{6N} \,\middle|\, \|\z_{\fp_0}\|_{2,1} \le \tau_{\fp_0}, \; \|\z_{\fc}\|_{2,1} \le \tau_{\fc} \right\}.
\end{equation}
If $(\x^*,\z^*)$ is a minimizer of Eq.~\eqref{eq:jr-linearly-constrained}, then $\x^*$ is a minimizer of Eq.~\eqref{eq:jr-constrained} and satisfies $\vec{A}\x^*=\z^*$.

The augmented Lagrangian associated with the constrained problem in Eq.~\eqref{eq:jr-linearly-constrained} is formulated as
\begin{equation}\label{eq:AL}
\mathcal{L}_{\beta}\left(\x,\z, \vl\right)
= J(\x) + I_{\X^{\mathrm{SB}}}(\x) + I_{\Z}(\z)
+ \tfrac{\beta}{2}\|\vec{A}\x-\z+\tfrac{\vl}{\beta}\|^2_2
-\tfrac{1}{2\beta}\|\vl\|^2_2,
\end{equation}
where $\vl \in \mathbb{R}^{6N}$ denotes the Lagrange multiplier and $\beta > 0$ is the penalty parameter.
The corresponding
Lagrangian minimax formulation is
\begin{equation}\label{eq:saddle}
\min_{\x,\z}\max_{\vl}\mathcal{L}_{\beta}(\x,\z,\vl).
\end{equation}
The linearly constrained problem is addressed using the alternating direction method of multipliers (ADMM)~\cite{boyd2011distributed,parikh2014proximal}.
Minimization steps with respect to $\x$ and $\z$ are alternated with an ascent update with respect to $\vl$.
The formal updates for the $k$-th ADMM iteration are
\begin{align}
\label{eq:x}\x^{k+1} &= \argmin_{\x}\; J(\x) +I_{\X^{\mathrm{SB}}}(\x) + \tfrac{\beta}{2}\|\vec{A}\x-\z^k+\tfrac{\vl^{k}}{\beta}\|^2_2, \\
\label{eq:z}\z^{k+1} &= \argmin_{\z}\; I_{\Z}(\z)+ \tfrac{\beta}{2}\|\vec{A}\x^{k+1}-\z+\tfrac{\vl^{k}}{\beta}\|^2_2,\\
\label{eq:lambda}\vl^{k+1} &= \vl^{k} + \beta\left(\vec{A}\x^{k+1} - \z^{k+1}\right).
\end{align}

A single sweep of block-coordinate updates was used as a heuristic for solving the $\x$-subproblem in Eq.~\eqref{eq:x}, motivated by sequential block updates for nonconvex problems~\cite{wang2019global}. With $\z^k$, $\vl^k$, and $\beta$ fixed, IP was updated using $\fc^k$, followed by an SOS update using $\fp_0^{k+1}$. Each block was updated using projected Barzilai--Borwein (BB) optimization with nonmonotone backtracking, starting from the current estimate~\cite{jeong2025revisiting,birgin2000nonmonotone}. The updated IP and SOS estimates form $\x^{k+1}$ for the projection and multiplier updates in Eqs.~\eqref{eq:z} and~\eqref{eq:lambda}. No theoretical convergence guarantee is established here for the resulting JR algorithm.

The relative-change criterion
for accepted BB iterates, indexed by $j$, is
\begin{equation*}
\|\vv^{j+1}-\vv^j\|_{\infty}
\le \epsilon_{\vv}^{\mathrm{BB}}\,
\|\vv^{j+1}-v_b\vec{1}\|_{\infty},
\end{equation*}
where
$\vec{1}$ is the all-ones vector of the same length as $\vv$, and $\epsilon_{\vv}^{\mathrm{BB}}$ is a block-specific tolerance.
The relative-change criterion is evaluated
after the second accepted update, except when the first update leaves the estimate unchanged. Each block solve also has an iteration limit and ends at the last accepted iterate if backtracking fails.
\par

The ADMM iterations terminate when both of the following relative stopping criteria are satisfied
after at least two iterations, or when the iteration limit $K_{\mathrm{ADMM}}$ is reached~\cite{boyd2011distributed,xu2017adaptive}:
\begin{equation}\label{eq:stopping-rule}
    \|\vec{r}^{k+1}\|_2 \le \epsilon_{\mathrm{rel}} \max \left( \|\vec{A}\x^{k+1}\|_2, \|\z^{k+1}\|_2 \right) \, \text{and} \, \|\vec{s}^{k+1}\|_2 \le \epsilon_{\mathrm{rel}} \|\vec{A}^{\mathsf{T}}\vl^{k+1}\|_2,
\end{equation}
where $\vec{r}^{k+1} \coloneqq \vec{A}\x^{k+1} - \z^{k+1}$ and $\vec{s}^{k+1} \coloneqq \beta \vec{A}^{\mathsf{T}}(\z^{k+1} - \z^k)$ represent the primal and dual residuals, respectively.
The parameter $\epsilon_{\mathrm{rel}} > 0$ denotes a prescribed relative tolerance.
The IP and SOS TV blocks are combined when computing the residual norms, rather than normalized separately.
The relative residuals used in the stopping criteria are also employed for penalty adjustment:
\begin{equation*}
R^{k+1}=\frac{\|\vec r^{k+1}\|_2}{\max(\|\vec A\x^{k+1}\|_2,\|\z^{k+1}\|_2)},
\qquad
S^{k+1}=\frac{\|\vec s^{k+1}\|_2}{\|\vec A^{\mathsf T}\vl^{k+1}\|_2}.
\end{equation*}
The penalty parameter is adaptively updated from $\beta^{k}$ to $\beta^{k+1}$
by residual balancing~\cite{jeong2025revisiting, boyd2011distributed}.
The unscaled multiplier $\vl$ is not rescaled.
If either normalization scale is zero, the penalty parameter remains
unchanged.

Data-fidelity gradients with respect to IP and SOS are computed using
the discrete-adjoint method described in~\cite{jeong2026pausct}.
When needed for SOS gradient evaluation, temporal checkpointing reduces wavefield storage by retaining selected states and recomputing the intervening time segments.

A coarse-to-fine grid-continuation strategy~\cite{suhonen2025reconstructing,song2025multi} is used with level-dependent forward models and constraints.
The IP and SOS estimates are upsampled by trilinear interpolation in physical coordinates with constant-background extension and then projected onto the
support-and-bound sets at the next grid level.
Algorithm~\ref{alg:multiscale-jr} summarizes the procedure over $L$ grids.
The grids, initialization, and numerical parameters for each study are specified below.
In the algorithm, $Q_k(\fp_0,\fc)$ denotes the objective on the right-hand side of Eq.~\eqref{eq:x}, with $\z^k$, $\vl^k$, and $\beta=\beta^k$ fixed.
The notation
$\approx\argmin$ indicates an inexact block update using
projected BB optimization, initialized at the current block estimate.
\par

\begin{algorithm}[htbp]
\caption{Multiscale ADMM for constrained
JR with block-coordinate primal updates}
\label{alg:multiscale-jr}
\begin{algorithmic}[1]
\REQUIRE Grids ordered from coarse to fine, level-dependent models and constraints, and solver parameters.
\FOR{$\ell=1,\ldots,L$}
    \STATE Initialize IP and SOS from the prescribed starting fields if $\ell=1$; otherwise upsample the preceding estimates by trilinear interpolation.
    \STATE Project onto the current support-and-bound sets; set $\z^0=\vec{A}\x^0$, $\vl^0=\vec{0}$, and the prescribed initial $\beta^0$.
    \FOR{$k=0,\ldots,K_{\mathrm{ADMM}}-1$}
        \STATE $\fp_0^{k+1}\approx\argmin_{\fp_0}\,Q_k(\fp_0,\fc^k)$ \quad (projected BB).
        \STATE $\fc^{k+1}\approx\argmin_{\fc}\,Q_k(\fp_0^{k+1},\fc)$ \quad (projected BB).
        \STATE Update $\z^{k+1}$ and $\vl^{k+1}$ by Eqs.~\eqref{eq:z} and \eqref{eq:lambda}.
        \STATE Set $\beta^{k+1}=\beta^k$; if $k\ge1$ and both $R^{k+1}$ and $S^{k+1}$ are defined, update $\beta^{k+1}$ by residual balancing.
        \STATE \textbf{break} if $k\ge1$ and Eq.~\eqref{eq:stopping-rule} holds.
    \ENDFOR
\ENDFOR
\end{algorithmic}
\end{algorithm}

\section{Virtual imaging studies} \label{ns}
Two virtual imaging studies were conducted to evaluate the constrained 3D JR method:
\begin{itemize}
    \item \textbf{Study~I---Evaluation in the presence of SOS heterogeneity:}
    Constrained 3D JR was compared with reconstruction methods that neglected or simplified breast SOS heterogeneity and with a reference IP-only reconstruction (IR) using the known heterogeneous SOS distribution.

    \item \textbf{Study~II---Impact of approximate AA modeling:}
    The sensitivity of constrained 3D JR to mismatch in the AA prefactor and power-law exponent was evaluated.
\end{itemize}

\subsection{Generation of 3D NBPs and corresponding IP distributions}\label{ns:nbp}
Anatomically realistic 3D
NBPs developed specifically for virtual imaging studies in PACT~\cite{park2023stochastic} were employed in both
studies.
These digital phantoms
capture variations in breast shape, size, and tissue volume fractions, as well as
spatial heterogeneity in tissue properties.
In this study,
breast shape and size were held fixed across all NBPs to represent breasts imaged using a specific breast stabilizer cup,
while the internal tissue composition was varied.
A total of 82 NBPs were generated to represent four types of breast density defined by
the BI-RADS classification~\cite{radiology2013acr}: A (almost entirely fatty), B (scattered fibroglandular density), C (heterogeneously dense), and D (extremely dense).
Specifically, 21 NBPs were generated for each of types B and D
and 20 for each of types A and C.
Based on 3D tissue label maps, functional, optical, and acoustic property maps were produced. The modeled tissue properties, except for ambient density, and their stochastic spatial assignment are described in~\cite{park2023stochastic}. In the present study, ambient density was assumed to be
spatially uniform
and equal to
that of water for all 82 NBPs.
All NBPs were defined on a Cartesian grid of $720 \times 720 \times 376$ voxels with an isotropic spacing of 0.25~mm.
Eighty NBPs were used as a \emph{calibration set} to compute the prior statistics required to establish
the admissible sets $\X_{\fp_0}$ and $\X_{\fc}$.
The remaining two phantoms, representing B-type and D-type breasts, were selected as test cases.

The IP distributions were generated using a virtual illumination geometry containing 20 arc-shaped illuminators, corresponding to \textit{System~A} described in~\cite{park2025virtual}.
Each illuminator consisted of five linear fiber-optic segments with varying emitter densities
to achieve approximately uniform illumination over the breast surface.
Based on this illumination geometry and the generated optical property maps, photon transport was simulated using the Monte Carlo method implemented in \texttt{MCX}~\cite{fang2009monte,yu2018scalable}.
Illumination from each segment was modeled as a line source with conical emission characterized by a half-angle of $42^\circ$~\cite{park2025virtual}, with the remaining simulation settings adopted from~\cite{park2025virtual}.
The variation in emitter density was approximated by applying segment-specific weights
to the corresponding optical fluence maps.
These weights were determined by least-squares fitting to minimize the spatial variation in the summed weighted fluence from all segments of all illuminators over the breast surface.

\begin{figure}[H]
    \centering
    \includegraphics[width=1\textwidth]{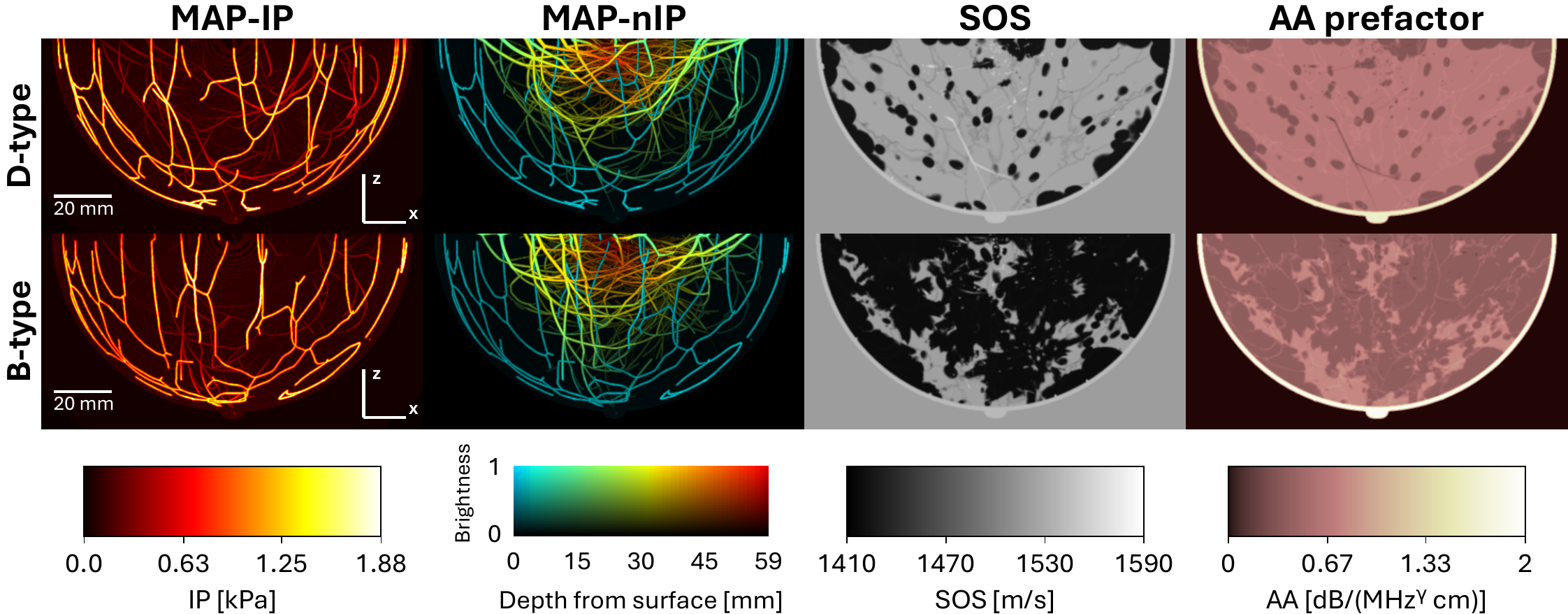}
    \caption{D-type (top) and B-type (bottom) test phantoms on the \SI{0.25}{mm} data-generation grid. From left to right, the panels show the maximum-amplitude projection of IP along the $y$-axis (MAP-IP), the depth-color-encoded maximum-amplitude projection of fluence-normalized IP
    (MAP-nIP), and cross-sectional slices of the SOS and AA prefactor maps at $y=-0.5$~mm. The power-law exponent $\gamma$ was 1.3635 for the D-type phantom and 1.1642 for the B-type phantom. The display procedure for MAP-nIP is described in Section~\ref{ns:visualization}.}
    \label{fig:true}
\end{figure}

The IP distribution for each NBP was subsequently
computed as the elementwise product of the resulting optical fluence map, the heterogeneous optical absorption map, and a spatially constant Gr\"uneisen parameter set to 1.
For both testing cases, maximum-amplitude projections of the IP (MAP-IP) and
fluence-normalized IP (MAP-nIP),
together with central $x$-$z$ slices of the SOS and AA distributions, are presented in Fig.~\ref{fig:true}.
Details of the MAP-nIP visualization are provided in Section~\ref{ns:visualization}.

\subsection{Simulation of pressure data} \label{ns:simulation}
The assumed virtual ultrasonic detection system had
a partial hemispherical ultrasonic transducer array with 320 tomographic views uniformly spaced in azimuth over $360^\circ$ about the $z$-axis. At each tomographic view, 96 idealized point transducer elements were uniformly distributed along an arc with a scanning radius of \SI{85}{mm}, spanning polar angles from $90.5^\circ$ to $170.5^\circ$, measured from the positive $z$-axis. This configuration yielded a total of 30,720 ($320 \times 96$) transducer element locations.
For \textbf{Study~I}, the locations were mapped onto the \SI{0.5}{mm} grid, and coincident locations were removed, leaving 30,008 distinct detection sites.
Traces were simulated
over \SI{120}{\micro\second} at a sampling frequency of 20~MHz, yielding 2,401 time samples including $t=0$.
Study~II used the same detection sites and native time samples.

Acoustic propagation was simulated using
the \textit{k}-space pseudospectral time-domain (\textit{k}-PSTD) method~\cite{treeby2010modeling,treeby2010k} implemented in the JAX-based PA-USCT software~\cite{jeong2026pausctsoftware}.
The spatial grid spacing and time step size were fixed at \SI{0.25}{mm} and \SI{0.05}{\micro\second}, respectively, corresponding to a Courant--Friedrichs--Lewy
number of 0.318 for a maximum SOS of \SI{1590}{\metre\per\second}.
Perfectly matched layers (PMLs) with a thickness of 4~mm were applied at all boundaries of the computational domain~\cite{berenger1994perfectly}.
In both virtual imaging studies, the same physical PML thickness and strength parameter $\alpha_{\mathrm{PML}}=4$ were used for data generation and reconstruction.

Pressure data were generated from the two testing NBPs using a lossless acoustic model for \textbf{Study~I} and a lossy acoustic model incorporating spatially varying AA for \textbf{Study~II}.
In both studies, a spatially uniform ambient density of \SI{997.3}{kg/m^3} was assumed for both data generation and reconstruction.
Additive white Gaussian noise was added to the simulated pressure data
at the noise levels specified for each study.
The signal-to-noise ratio (SNR) was defined as $10\log_{10}(P_{\mathrm{signal}}/P_{\mathrm{noise}})$, where $P_{\mathrm{signal}}$ and $P_{\mathrm{noise}}$ denote the respective powers of the signal and added noise.
A single Gaussian noise realization was generated for each testing phantom using a distinct random seed and scaled based on the power of the corresponding pressure data to achieve the specified SNR levels in both studies.
The measurement datasets for each study were defined as follows:
\begin{itemize}
    \item \textit{Lossless} datasets for \textbf{Study~I}: AA was neglected in both data generation and reconstruction.
    Noise was added to achieve
    SNR
    levels of
    12~dB and 6~dB, yielding
    four noisy datasets
    for the two testing NBPs.
    \item \textit{Lossy} datasets for \textbf{Study~II}:
    The power-law exponent $\gamma$ was set to 1.1642 and 1.3635 for the B-type and D-type breasts, respectively.
    Noise was added to achieve an SNR of 12~dB for each testing NBP.
\end{itemize}

\subsection{Image reconstruction}\label{ns:recon}
The constrained 3D JR method is hereafter referred to as \emph{full JR}. In \textbf{Study~I}, full JR was compared with uniform-SOS IR, parameterized JR with a two-region SOS model (2-SOS JR), and reference IR using
the known heterogeneous SOS distribution. In \textbf{Study~II}, full JR was compared with IP-only reconstructions
performed using two distinct AA models. For all reconstruction methods, the final images
were obtained
on the same Cartesian grid with $\dx=\SI{0.5}{mm}$.

\subsubsection{Full JR}\label{ns:fulljr}
The grid-continuation procedure in Section~\ref{method:image-recon} was applied using
Cartesian grids with successively finer voxel spacings of \SI{2}{mm}, \SI{1}{mm}, and \SI{0.5}{mm}.
For full JR in \textbf{Study~I}, the corresponding computational grid sizes, including PMLs, were $108\times108\times60$, $192\times192\times108$, and $360\times360\times192$, respectively.
On the coarsest grid, the IP and SOS estimates were initialized to spatially uniform values of \SI{0}{Pa} and \SI{1520.6}{\metre\per\second} (the SOS of water), respectively.
The final reconstruction grid was coarser than the \SI{0.25}{mm} grid used to generate the measurement data, thereby avoiding an
inverse crime associated with identical spatial discretization~\cite{kaipio2007statistical}.
The same grids and temporal sampling and filtering procedures were used in \textbf{Study~II}.

In the forward and adjoint propagation models,
time steps of
\SI{0.4}{\micro\second}, \SI{0.2}{\micro\second}, and \SI{0.1}{\micro\second} were used for the \SI{2}{mm}, \SI{1}{mm}, and \SI{0.5}{mm} grids, respectively.
Using the minimum SOS of \SI{1410}{\metre\per\second} observed in the calibration set and a minimum requirement of two grid points per acoustic wavelength for the $k$-PSTD method, the corresponding maximum resolvable acoustic
frequencies were \SI{0.3525}{MHz}, \SI{0.705}{MHz}, and \SI{1.41}{MHz}, respectively~\cite{jeong2026pausct}.
In both virtual imaging studies, the simulated measurement data
retained their original temporal sampling, and only model predictions were interpolated onto the original temporal grid
using cubic interpolation.

At each grid level, the same zero-phase low-pass finite impulse response filter with a Hamming window was applied to both predicted and measured traces, with its cutoff frequency set to the corresponding value specified
above~\cite{suhonen2025reconstructing}.
The fixed detection sites were represented directly on the \SI{0.25}{mm} data-generation grid and \SI{0.5}{mm} reconstruction grid; band-limited interpolation was used to model pressure measurements at these sites on the coarser grids~\cite{jeong2026pausct}.
For SOS gradient evaluation on the \SI{0.5}{mm} grid, two intermediate temporal checkpoints were used. The EIR was not modeled in either virtual imaging study.
\par

\begingroup
\emergencystretch=1em
The following paragraphs describe the determination of the TV-norm weights,
the object constraints, and the AA model used in \textbf{Study~II}.
\par\endgroup

\paragraph{\textbf{Weights for the TV norms}}
For \textbf{Study~I}, reference IP and SOS distributions
on each reconstruction grid were obtained by applying a spherical spatial-frequency cutoff of
$1/(2\dx)$ to the distributions on the native grid, followed by
sampling at the reconstruction grid points.
Spatial frequencies below the cutoff were retained without tapering, and those at or above it were removed.
The constant SOS background was subtracted before filtering and restored after sampling.
On the \SI{2}{mm} and \SI{1}{mm} grids, $\weip$ and $\weic$ were set to the reciprocals of the 99th percentiles of the corresponding TV norms across the 80 calibration NBPs.
On the \SI{0.5}{mm} grid, the weights were set to the reciprocals of the TV norms of the corresponding
filtered distributions of the testing NBP.
The same reference distributions
and TV-norm weights were used in \textbf{Study~II}.

\paragraph{\textbf{Object constraints}}
The support regions, bound ranges, and thresholds on the TV norms were specified as follows.
\begin{itemize}
    \item \textbf{Known support regions:}
    In \textbf{Study~I}, the IP support region comprised grid points
    within a hemisphere of radius \SI{84.75}{mm}, centered at the array origin and restricted to $z\le0$.
    This region included the water surrounding the breast, allowing for the
    reconstruction of weak
    photoacoustic signals arising from optical absorption in water.
    The SOS support region was defined by dilating the true
    breast
    boundary by 4~mm, reflecting
    practical imaging scenarios
    in which the exact object boundary is not known \textit{a priori}.

    \item \textbf{Bound ranges:}
    The IP values were constrained to be nonnegative, and a numerically finite but effectively inactive upper bound was imposed so that the feasible set remained closed and bounded.
    The lower and upper bounds for the SOS estimates were set to \SI{1410}{\metre\per\second} and \SI{1590}{\metre\per\second}, respectively, corresponding to the minimum and maximum SOS values observed in the calibration set.

    \item \textbf{Thresholds on the TV norms:}
For the \SI{2}{mm} and \SI{1}{mm} grids in both virtual imaging studies, the normalized thresholds $\tau_{\fp_0}$ and $\tau_{\fc}$ in Eq. \eqref{eq:set-TV} were both set to 1 and shared by all testing cases.
    On the \SI{0.5}{mm} grid, the filtered and sampled reference distributions
    provided a scale for choosing the TV-norm thresholds. For $\vv\in\{\fp_0,\fc\}$, the threshold was set as
    \begin{equation}
        \tau_{\vv} = a_{\vv} w_{\vv}\|\vv^{\mathrm{ref}}\|_{\mathrm{TV}},
    \end{equation}
    where $\vv^{\mathrm{ref}}$ denotes the corresponding reference distribution
    described above.
    Its TV norm is not assumed to equal the unknown TV norm
    of an ideal reconstruction on the target grid.
    The factors $a_{\vv}$ therefore specify ratios to this reference scale without establishing constraint tightness relative to such a reconstruction.
    In \textbf{Study~I}, the four combinations $a_{\fp_0},a_{\fc}\in\{0.8,1.2\}$ were evaluated for full JR, and both IP factors were evaluated for reference IR, uniform-SOS IR, and 2-SOS JR.
    The quantitative results
    for all these settings are reported in Tables~\ref{tab:study1_nmse} and~\ref{tab:study1_dsc}.
    Based on the visual and quantitative comparisons in Section~\ref{results:study1}, $(a_{\fp_0},a_{\fc})=(0.8,0.8)$ was selected for the representative full-JR figures.
    The corresponding reference IR, uniform-SOS IR, and 2-SOS JR figures used $a_{\fp_0}=0.8$.
    These factors were held fixed across the AA modeling conditions in \textbf{Study~II}.
    \par
\end{itemize}

\paragraph{\textbf{AA modeling}}
In \textbf{Study~II}, the true heterogeneous AA prefactor map and power-law exponent used to generate the \emph{lossy} datasets were assumed to be unknown during image reconstruction.
Fixed approximations of both quantities were therefore employed.
An assumed breast region was first defined by eroding the SOS support region by \SI{8}{mm}
to reflect
uncertainty in the exact breast boundary.
A constant AA prefactor equal to the mean value in the calibration set was assigned within this region, and the AA prefactor of water was assigned outside it.
The same interior and exterior prefactor values were used for both testing cases.
Each prefactor map was smoothed using a Gaussian kernel with a standard deviation of \SI{4}{mm} and subsequently resampled onto each reconstruction grid using trilinear interpolation.
This
approximation is
referred to as the \textit{two-region AA prefactor}
(2-AA) model.
The power-law exponent $\gamma$ was fixed at
the mean value in the calibration set, 1.2248, for both testing cases, introducing a model mismatch with the values used to generate the lossy pressure data described in Section~\ref{ns:simulation}.
Both the 2-AA model and the exponent were held fixed during reconstruction, while only the IP and SOS distributions were estimated.

\subsubsection{IP-only reconstructions}\label{ns:comparison-ref}
With the SOS and AA parameters fixed, the data fidelity term in Eq.~\eqref{eq:data-fidelity} was minimized over the same IP admissible set as in full JR. The ADMM procedure in Section~\ref{method:image-recon} retained the splitting for the IP TV constraint, and the same multiscale continuation strategy was used.

In \textbf{Study~I}, uniform-SOS IR and reference IR used this
procedure, with the same pressure traces, temporal filtering, and IP constraints. For
uniform-SOS IR,
candidate SOS values spaced at \SI{1}{\metre\per\second} intervals were evaluated by performing IP reconstructions using universal backprojection~\cite{xu2005universal}. For each combination of test NBP
and SNR level, the SOS value yielding the lowest
normalized mean squared error (NMSE, Eq.~\eqref{eq:nmse}) relative to the reference IP distribution was selected. The same SOS value of
\SI{1521}{\metre\per\second}
was selected in all four cases and held fixed throughout the domain for uniform-SOS IR. Its proximity to the water SOS of \SI{1520.6}{\metre\per\second} may reflect the influence of high-amplitude superficial IP structures on the NMSE.

Reference IR used the known heterogeneous SOS distribution shown in Fig.~\ref{fig:true}, resampled
from the native NBP grid with a voxel spacing of \SI{0.25}{mm} onto the reconstruction grid using
the spatial-frequency cutoff and sampling procedure described in Section~\ref{ns:fulljr}. The IP TV factors of 0.8 and 1.2 were evaluated for both methods on the \SI{0.5}{mm} grid.

The two reference IRs in \textbf{Study~II} used the same reference SOS distribution and differed in their AA parameters. One used the 2-AA model and fixed power-law exponent employed in full JR. The other used the phantom-specific power-law exponent and the AA prefactor map obtained by applying the same spherical cutoff and sampling procedure to the native AA prefactor map.
The resulting values were bounded below by the AA prefactor of water.
\subsubsection{2-SOS JR}\label{ns:comparison-pjr}
The two-region SOS model represented the breast and surrounding water as two regions with
uniform SOS values~\cite{matthews2018parameterized}.
The IP distribution and the uniform breast SOS $c_p$ were estimated jointly, with the water SOS $c_{\mathrm{w}}$ held fixed. The corresponding SOS distribution was
\begin{equation}\label{eq:two-region-sos}
[\fc(c_p)]_n =
\begin{cases}
c_p, & \br^{[n]} \in \Omega_{\fc}, \\
c_{\mathrm{w}}, & \br^{[n]} \notin \Omega_{\fc}.
\end{cases}
\end{equation}
Here, $\Omega_{\fc}$ denotes
the breast support region
used in full JR (Section~\ref{ns:fulljr}). The constrained problem in Eq.~\eqref{eq:jr-constrained} retained the same
IP admissible set as in full JR, whereas the SOS admissible set was restricted to
two-region maps of the form in Eq.~\eqref{eq:two-region-sos}.
In \textbf{Study~I}, $c_{\mathrm{w}}$ was set to \SI{1520.6}{\metre\per\second}, and $c_p$ was constrained to \SIrange{1410}{1590}{\metre\per\second}. The
ADMM procedure described in Section~\ref{method:image-recon} was adapted to this parameterized problem.
Each ADMM iteration used one BB optimization
for $\fp_0$ followed by one for $c_p$, with TV splitting applied only to $\fp_0$. The same multiscale continuation strategy as in full JR was used. When transitioning to a finer grid, the interpolated SOS estimate within the new support region was replaced by
its spatial mean to retain the two-region representation.

\subsubsection{Optimization parameters}\label{ns:optimization}

\begingroup\emergencystretch=1em
For all iterative reconstructions in both virtual imaging studies, the ADMM relative tolerances were $10^{-2}$, $10^{-2}$, and $5\times10^{-3}$ on the \SI{2}{mm}, \SI{1}{mm}, and \SI{0.5}{mm} grids, respectively.
The initial penalties on these grids were $256$, $1024$, and $2^{18}$ in \textbf{Study~I} and $256$, $1024$, and $4096$ in \textbf{Study~II}.
The iteration limits at each grid level were 100 per BB solve and 200 for ADMM.
Residual balancing used an imbalance factor of 5 and a penalty update factor of 2, with $\beta\in[2^{-10},2^{20}]$.
For IP, the relative BB tolerance was $5\times10^{-4}$ and the initial coefficient was $10^8$, with IP expressed in Pa.
For SOS, the relative BB tolerance was $5\times10^{-2}$ in both JR methods, with initial coefficients of $10^8$ for full JR and $10^9$ for the breast SOS parameter in 2-SOS JR.
SOS was expressed in m/s for these updates.\par\endgroup

\subsection{Visualization of IP distributions} \label{ns:visualization}
Due to optical attenuation, optical fluence decreases rapidly with depth, leading to a corresponding decrease in IP magnitude.
As a result, superficial structures can dominate direct visualizations of IP distributions, obscuring deeper structures. To improve the visibility of deeper structures, both the true and reconstructed IP distributions were normalized by the true optical fluence for visualization.
The fluence map was first smoothed on its native grid using a Gaussian kernel with a standard deviation of \SI{0.25}{mm} and then sampled at the reconstruction grid points.
Both the true and reconstructed IP volumes were divided voxel-wise by $\boldsymbol{\Phi}+\epsilon$, where $\boldsymbol{\Phi}$ denotes
the smoothed and sampled true optical fluence and $\epsilon=10^{-3}\max(\boldsymbol{\Phi})$
is a
stabilizer shared by all IP distributions for each phantom.
The resulting volumes are referred to as normalized IP (nIP) distributions.
For display purposes only, each nIP distribution was scaled by dividing it
by 0.67 times the maximum value of the corresponding true nIP distribution, and the resulting values were
clipped to
$[0,1]$.
Finally, color hue was assigned according to voxel depth from the breast surface, whereas brightness was assigned according to the scaled nIP magnitude.
The resulting MAP-nIP images, in which depth is represented by color, are shown for the two testing cases in Fig.~\ref{fig:true}.

\subsection{Evaluation metrics}\label{ns:eval}

\subsubsection{Normalized mean squared error}
To quantitatively assess reconstruction accuracy, the NMSE was computed.
Let $\vv$ denote a reconstructed IP or SOS volume on the \SI{0.5}{mm} grid, i.e., $\vv\in\{\fp_0,\fc\}$.
The corresponding reference
distribution, $\vv^{\mathrm{ref}}$, was obtained from the true distribution using the
spatial filtering and sampling described in Section~\ref{ns:fulljr}. The
NMSE was defined as
\begin{equation}\label{eq:nmse}
\mathrm{NMSE} \coloneqq
\frac{\sum_{n\in\mN}\left([\vv^{\mathrm{ref}}]_n - [\vv]_n\right)^2}
{\sum_{n\in\mN} \left([\vv^{\mathrm{ref}}]_n - v_b\right)^2},
\end{equation}
where $v_b$ denotes the background value: \SI{0}{Pa} for
IP and \SI{1520.6}{\metre\per\second} for
SOS.

\subsubsection{Dice similarity coefficient}

To assess how well
vessel structures identifiable in the reference IP distribution were recovered in the reconstructed IP distributions,
the Dice similarity coefficient (DSC)~\cite{dice1945measures} was computed between vessel masks derived from the reference and reconstructed IP distributions.

For this purpose, the IP volumes underwent different processing from those
used for visualization in Section~\ref{ns:visualization}.
Each IP volume
was divided voxel-wise by the true optical fluence and
linearly rescaled such that
its 1st and 99.5th percentiles within the object mask corresponded to 0 and 1, respectively.
Values were then clipped to $[0,1]$. The resulting volume was smoothed using a Gaussian kernel
with a standard deviation of \SI{0.25}{mm}.
A multiscale vessel enhancement (\textit{Frangi}) filter~\cite{frangi1998multiscale} was subsequently applied at scale parameters of 0.5, 1, 2, and 3 voxels. The Frangi contrast parameter was set automatically,
and each resulting vesselness volume was normalized by its maximum.
The
reference vessel mask was obtained by thresholding
the vesselness image derived from the reference IP distribution
at the 97th percentile within the object mask.
For each reconstructed nIP image, candidate vessel masks were generated using thresholds of
0.001--0.009 in increments
of 0.001 and 0.010--0.200 in increments
of 0.005.
Components containing fewer than 500 voxels were removed from the reference mask and each candidate reconstructed mask using 26-connectivity. The candidate mask yielding the highest DSC relative to the reference vessel mask over the full evaluated depth range of 0--48~mm was then selected.

Using the selected vessel masks, DSC values were
computed separately for three depth ranges measured from the breast surface: shallow (0--16~mm), middle
(16--32~mm), and deep (32--48~mm).
The resulting DSC values are
strongly dependent on the parameters used for vessel enhancement and thresholding.
Because
the reference vessel mask was derived from the reference IP distribution rather than from anatomical vessel labels, and the segmentation thresholds for the reconstructed distributions were
optimized against this
fixed
mask,
the DSC values should be interpreted as
complementary indicators of vessel recovery under reference-guided threshold selection, rather than as measures of anatomical vessel segmentation performance achievable in practice.
Reconstruction accuracy was
assessed primarily by NMSE, whereas DSC values were
interpreted in conjunction
with qualitative image assessment.

\begin{figure}[htbp]\centering
    \includegraphics[width=1\textwidth]{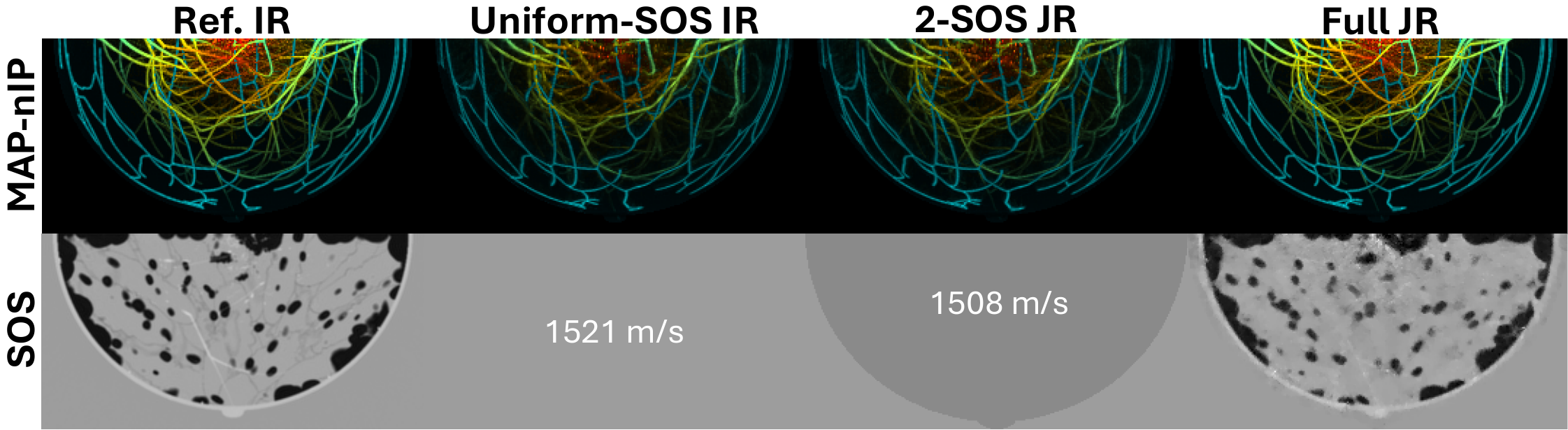}\\[0.1cm]
    \includegraphics[width=1\textwidth]{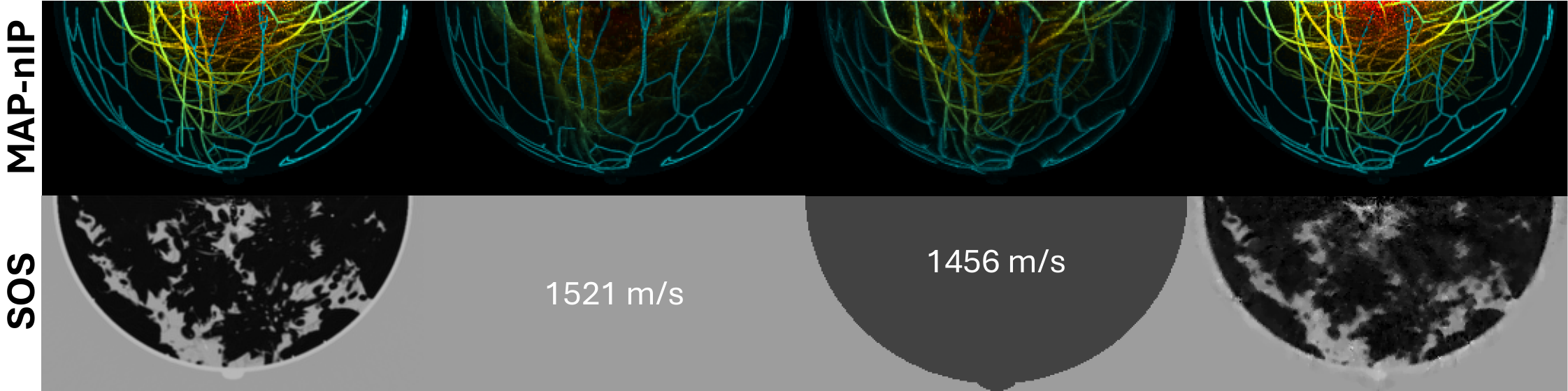}
    \caption{Comparison of reconstruction methods in \textbf{Study~I} at an SNR of 12~dB. The upper and lower panels show the D-type and B-type cases, respectively. From left to right, the columns
    show reference IR, uniform-SOS IR, 2-SOS JR, and full JR. The upper row in each panel shows MAP-nIP images with depth encoded by color. The lower row shows cross-sectional slices of the heterogeneous SOS distributions at $y=-0.5$~mm for reference IR and full JR, and
    scalar SOS values for uniform-SOS IR and 2-SOS JR. Reference IR used the reference SOS distribution obtained from the \SI{0.25}{mm} phantom in Fig.~\ref{fig:true} by applying spherical spatial-frequency cutoff and sampling on the \SI{0.5}{mm} grid. The labels for uniform-SOS IR and 2-SOS JR
    indicate the selected uniform SOS and estimated breast SOS, respectively, rounded to the nearest meter per second. The IP TV factor was $a_{\fp_0}=0.8$ for all methods, with $a_{\fc}=0.8$ for full JR.
    The IP images from full JR and reference IR show
    similar vascular detail in both phantoms, while those from the other methods exhibit greater blurring of vascular structures,
    particularly in the B-type case.}
    \label{fig:study1-comparison}
\end{figure}

\begin{figure}[htbp]\centering
    \includegraphics[width=1\textwidth]{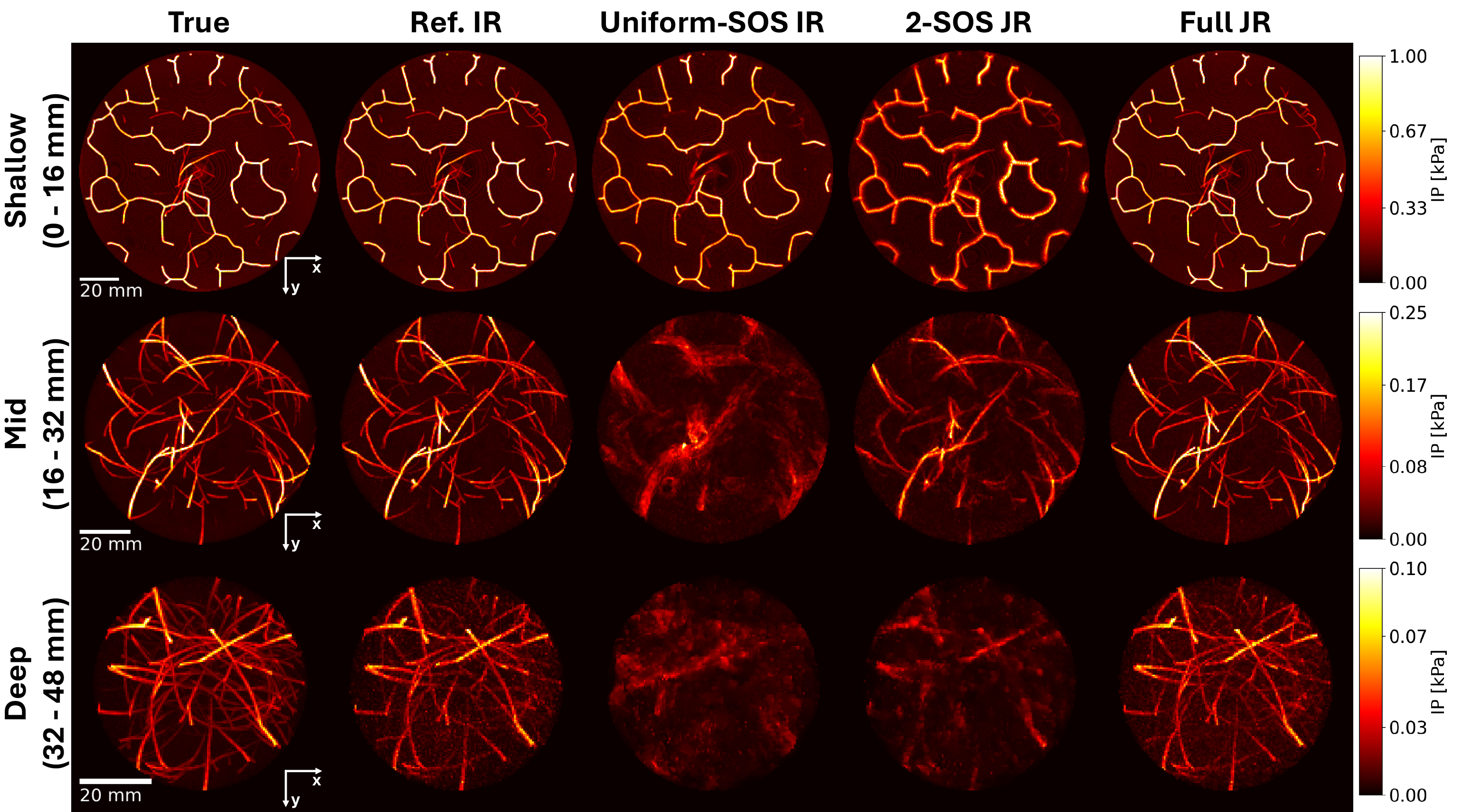}
    \caption{MAPs of IP for the B-type phantom in \textbf{Study~I} at an SNR of 12~dB, shown for the
    shallow (0--16~mm), middle (16--32~mm), and deep (32--48~mm) depth ranges.
    From left to right, the columns show the spatially filtered reference IP, reference IR, uniform-SOS IR, 2-SOS JR, and full JR. The IP TV factor was $a_{\fp_0}=0.8$ for all methods, with $a_{\fc}=0.8$ for full JR. The IP projections are displayed without fluence normalization using
    a common color scale
    for each depth range. The corresponding
    DSC values are reported in Table~\ref{tab:study1_dsc}. The IP images from
    full JR and reference IR show
    comparable vascular structures in the middle and deep regions, whereas those from uniform-SOS IR exhibit
    comparable major vascular structures
    only in the shallow region. With 2-SOS JR, vessels appear
    better defined than with uniform-SOS IR in the middle and deep regions but
    less sharply focused than with full JR across all three regions.}
    \label{fig:study1-detectability}
\end{figure}

\section{Virtual imaging results} \label{results}
\subsection{Study~I---Evaluation in the presence of SOS heterogeneity}\label{results:study1}

Figure~\ref{fig:study1-comparison} shows the MAP-nIP images, with depth encoded by color, and SOS maps obtained
from the \emph{lossless} datasets at an SNR of 12~dB for both test NBPs.
The comparison includes reference IR, uniform-SOS IR, 2-SOS JR, and full JR.
For the B-type phantom, Fig.~\ref{fig:study1-detectability} presents IP MAPs for three depth ranges: shallow (0--16~mm), middle (16--32~mm), and deep (32--48~mm).
Both figures show results obtained with
$a_{\fp_0}=0.8$ for all methods and $a_{\fc}=0.8$ for full JR.

Reference IR provides a benchmark for IP reconstruction.
Even when
the known heterogeneous SOS distribution was used,
the reference IR images in Fig.~\ref{fig:study1-comparison} show reduced
contrast and
continuity of
some deeper vessels in both phantoms relative to the corresponding true MAP-nIP images in Fig.~\ref{fig:true}. This loss of vascular detail is particularly apparent for the B-type phantom, as shown in Fig.~\ref{fig:study1-detectability}.
A likely explanation for the loss of detail at depth is that optical attenuation reduces the IP amplitudes of deeper vessels, making the corresponding photoacoustic signals
more susceptible to measurement noise.

The uniform-SOS IR results in Fig.~\ref{fig:study1-comparison} show relatively sharp superficial vessels in both phantoms, with increasing blur at greater depths.
Vessels appeared less continuous at greater depths, especially in the B-type phantom, for which the
mean breast SOS differed more substantially
from the assumed uniform SOS value than that in
the D-type phantom. As shown in Fig.~\ref{fig:study1-detectability}, few continuous branches were visible in the middle and deep regions of the B-type phantom.
Superficial vessels can be reasonably well focused using
a uniform SOS close to that of water because much of their acoustic propagation paths to the detectors lie
in water.
The greater blur observed for deeper vessels may reflect the larger fraction of their propagation paths through heterogeneous breast tissue, for which the same SOS provides a less accurate approximation.

In Fig.~\ref{fig:study1-comparison}, some deeper vessels appear sharper with 2-SOS JR than with uniform-SOS IR in both phantoms.
The estimated breast SOS values of \SI{1508}{\metre\per\second} (D-type) and \SI{1456}{\metre\per\second} (B-type) were close to the respective mean breast SOS values of \SI{1500}{\metre\per\second} and \SI{1446}{\metre\per\second}.
The two-region model accounts for the bulk SOS difference between breast tissue and water, but not for spatial variations in SOS within the breast.
These unmodeled variations may explain the remaining blur and discontinuities in the reconstructed vascular structures.
In the B-type projections (Fig.~\ref{fig:study1-detectability}), several vessels in the middle and deep regions appear more continuous with 2-SOS JR than with uniform-SOS IR, although some superficial
vessels appear sharper with uniform-SOS IR.

The MAP-nIP images obtained with full JR in Fig.~\ref{fig:study1-comparison} were visually comparable to those obtained with reference IR in both phantoms.
Although some blur and local errors remained in the SOS estimates,
major spatial features of the
heterogeneous SOS maps were recovered by full JR.
Compared with uniform-SOS IR and 2-SOS JR, full JR yielded sharper and more continuous vessels, consistent with a reduction in
phase aberrations associated with spatial variations in SOS within the breast.
The B-type projections in Fig.~\ref{fig:study1-detectability} show continuous vessels with full JR across all three depth ranges.
In the middle and deep regions, full JR and reference IR show similar vascular branching patterns, including fine branches that appear blurred or are barely visible
with the simpler SOS models.

Tables~\ref{tab:study1_nmse} and~\ref{tab:study1_dsc} report NMSEs and depth-resolved DSCs, respectively, for all evaluated TV settings at both SNR levels.
Compared with uniform-SOS IR, 2-SOS JR yielded higher DSCs in the middle and deep regions of both phantoms, with greater improvements for
the B-type phantom.
For this phantom, however, the whole-volume IP NMSE was higher with 2-SOS JR, possibly because small displacements of high-amplitude superficial IP features contributed disproportionately to the squared error.
Full JR yielded lower whole-volume IP NMSEs and higher DSCs across all depth ranges
than either uniform-SOS IR or 2-SOS JR.
The IP NMSEs obtained with full JR were close to those with
reference IR, although the latter yielded higher DSCs
across depths.
These quantitative results support the visual comparisons in Figs.~\ref{fig:study1-comparison} and~\ref{fig:study1-detectability}.
For the phantoms and SNR levels considered here, the TV factor pair $(a_{\fp_0},a_{\fc})=(0.8,0.8)$ used in the figures yielded the lowest IP and SOS NMSEs among the four
pairs evaluated for full JR, with DSCs close to the highest values across those pairs.
The preferred TV factors
may depend on the object, imaging conditions, and evaluation metric.
\par

\begin{table}[t]
\centering
\caption{NMSE comparison of reconstruction methods in \textbf{Study~I}.}\label{tab:study1_nmse}
\small
\setlength{\tabcolsep}{6pt}
\renewcommand{\arraystretch}{1.15}
\begin{tabular}{cccccccc}
\toprule
\multicolumn{4}{c}{} & \multicolumn{2}{c}{D-type} & \multicolumn{2}{c}{B-type} \\
\cmidrule(lr){5-6}\cmidrule(lr){7-8}
Estimate & Method & $a_{\fp_0}$ & $a_{\fc}$ & 12 dB & 6 dB & 12 dB & 6 dB \\
\midrule
\multirow{10}{*}{IP} & \multirow{2}{*}{Ref.\ IR} & 1.2 & -- & 0.024 & 0.026 & 0.045 & 0.043 \\
& & 0.8 & -- & 0.015 & 0.018 & 0.031 & 0.029 \\
\cmidrule(lr){2-8}
& \multirow{2}{*}{Uniform-SOS IR} & 1.2 & -- & 0.177 & 0.175 & 0.162 & 0.161 \\
& & 0.8 & -- & 0.151 & 0.151 & 0.139 & 0.139 \\
\cmidrule(lr){2-8}
& \multirow{2}{*}{2-SOS JR} & 1.2 & -- & 0.171 & 0.170 & 0.469 & 0.469 \\
& & 0.8 & -- & 0.148 & 0.148 & 0.436 & 0.433 \\
\cmidrule(lr){2-8}
& \multirow{4}{*}{Full JR} & 1.2 & 1.2 & 0.032 & 0.032 & 0.038 & 0.037 \\
& & 1.2 & 0.8 & 0.030 & 0.030 & 0.036 & 0.036 \\
& & 0.8 & 1.2 & 0.021 & 0.022 & 0.027 & 0.027 \\
& & \textbf{0.8} & \textbf{0.8} & 0.020 & 0.020 & 0.025 & 0.025 \\
\midrule
\multirow{4}{*}{SOS} & \multirow{4}{*}{Full JR} & 1.2 & 1.2 & 0.087 & 0.081 & 0.037 & 0.035 \\
& & 1.2 & 0.8 & 0.059 & 0.064 & 0.032 & 0.031 \\
& & 0.8 & 1.2 & 0.064 & 0.065 & 0.032 & 0.029 \\
& & \textbf{0.8} & \textbf{0.8} & 0.047 & 0.050 & 0.025 & 0.025 \\
\bottomrule
\end{tabular}
\end{table}

\begin{table}[t]
\centering
\caption{DSC comparison of reconstruction methods in \textbf{Study~I}.}
\label{tab:study1_dsc}
\small
\setlength{\tabcolsep}{2.5pt}
\renewcommand{\arraystretch}{1.15}
\begin{tabular}{cccccccccccccc}
\toprule
 &  &  & &\multicolumn{2}{c}{Ref.\ IR} & \multicolumn{2}{c}{Uniform-SOS IR}
& \multicolumn{2}{c}{2-SOS JR} & \multicolumn{4}{c}{Full JR} \\
\cmidrule(lr){4-14}
& & & $a_{\fp_0}$&1.2&0.8& 1.2 & 0.8 & 1.2&0.8 & 1.2&1.2 & 0.8& 0.8\\
\cmidrule(lr){4-14}
&& &$a_{\fc}$& --&-- & -- & -- & -- & -- & 1.2&0.8 & 1.2& 0.8\\
\midrule
\multirow{6}{*}{\rotatebox{90}{D-type}} & \multirow{3}{*}{\rotatebox{90}{12~dB}} & S & & 0.975 & 0.982 & 0.756 & 0.769 & 0.824 & 0.849 & 0.955 & 0.956 & 0.966 & 0.969 \\
 &  & M & & 0.938 & 0.961 & 0.546 & 0.605 & 0.632 & 0.699 & 0.855 & 0.862 & 0.928 & 0.928 \\
 &  & D & & 0.767 & 0.837 & 0.353 & 0.393 & 0.429 & 0.483 & 0.659 & 0.666 & 0.768 & 0.765 \\
\cmidrule(lr){2-14}
 & \multirow{3}{*}{\rotatebox{90}{6~dB}} & S & & 0.949 & 0.979 & 0.749 & 0.767 & 0.834 & 0.847 & 0.928 & 0.929 & 0.963 & 0.961 \\
 &  & M & & 0.869 & 0.924 & 0.547 & 0.604 & 0.614 & 0.700 & 0.812 & 0.809 & 0.902 & 0.898 \\
 &  & D & & 0.639 & 0.733 & 0.344 & 0.394 & 0.421 & 0.470 & 0.603 & 0.602 & 0.718 & 0.716 \\
\midrule
\multirow{6}{*}{\rotatebox{90}{B-type}} & \multirow{3}{*}{\rotatebox{90}{12~dB}} & S & & 0.964 & 0.972 & 0.700 & 0.702 & 0.645 & 0.665 & 0.902 & 0.893 & 0.925 & 0.933 \\
 &  & M & & 0.877 & 0.924 & 0.036 & 0.032 & 0.510 & 0.590 & 0.721 & 0.747 & 0.848 & 0.851 \\
 &  & D & & 0.572 & 0.689 & 0.094 & 0.058 & 0.302 & 0.322 & 0.460 & 0.462 & 0.555 & 0.558 \\
\cmidrule(lr){2-14}
 & \multirow{3}{*}{\rotatebox{90}{6~dB}} & S & & 0.928 & 0.971 & 0.692 & 0.706 & 0.630 & 0.670 & 0.894 & 0.890 & 0.926 & 0.926 \\
 &  & M & & 0.772 & 0.888 & 0.036 & 0.033 & 0.517 & 0.581 & 0.649 & 0.664 & 0.831 & 0.809 \\
 &  & D & & 0.464 & 0.564 & 0.098 & 0.060 & 0.301 & 0.325 & 0.407 & 0.403 & 0.495 & 0.487 \\
\bottomrule
\end{tabular}

\vspace{2pt}
\begin{minipage}{\textwidth}
\footnotesize
\textit{Note:} S, M, and D denote shallow, middle, and deep depth ranges, corresponding to 0--16~mm, 16--32~mm, and 32--48~mm from the breast surface, respectively.
\end{minipage}
\end{table}

\subsection{Study~II---Impact of approximate AA modeling}\label{results:study2}

\begin{figure}[htbp]
    \centering
    \includegraphics[width=1\textwidth]{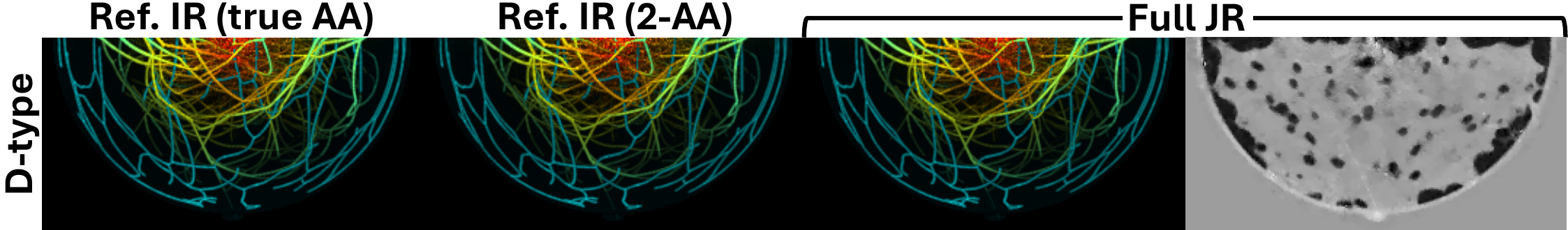}\\[0.1cm]
    \includegraphics[width=1\textwidth]{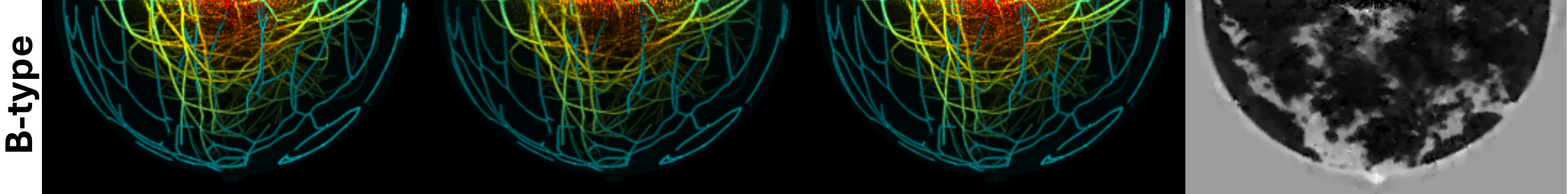}
\caption{Comparison of reconstruction results for \textbf{Study~II} using the \emph{lossy} datasets at an SNR of 12~dB.
The top and bottom rows correspond to the D-type and B-type testing cases, respectively.
The first column shows reference IR with the reference SOS and AA prefactor distributions
and the phantom-specific exponent used for data generation. The second column shows reference IR with the same SOS, the 2-AA model described in Section~\ref{ns:recon}, and a fixed power-law exponent of 1.2248.
The third column presents full JR
with the same 2-AA model and fixed exponent, and the fourth column
shows central $x$-$z$ slices of the corresponding SOS estimates.
The first three columns are displayed as MAP-nIP images with depth encoded
by color.
The corresponding true MAP-nIP images and SOS maps are shown in Fig.~\ref{fig:true}. All reconstructions used $a_{\fp_0}=0.8$, with $a_{\fc}=0.8$ additionally used for
full JR.
The major vascular patterns appear
similar across the three reconstructions in both phantoms.}
    \label{fig:study2-comparison}
\end{figure}

Figure~\ref{fig:study2-comparison} compares the reconstruction results obtained in \textbf{Study~II} from the \emph{lossy} datasets at an SNR of 12~dB.
Based on the results of \textbf{Study~I}, the IP
TV factor
was set to $a_{\fp_0}=0.8$ for all three approaches, and the SOS TV factor was set to
$a_{\fc}=0.8$ for full JR.
Both reference IRs used the known heterogeneous SOS distributions described in Section~\ref{ns:comparison-ref}.
The first reference IR employed the filtered and sampled reference AA prefactor map and the power-law exponent assigned to the corresponding testing NBP.
The second reference IR used the 2-AA model described in Section~\ref{ns:recon} and the fixed exponent of 1.2248.
Full JR employed
the same 2-AA model and fixed exponent while jointly estimating the IP and SOS distributions.
Table~\ref{tab:study2_nmse_dsc} summarizes the corresponding NMSE values and depth-resolved DSC values for the three approaches.
Because AA reduced the signal power in the \emph{lossy}
data, a lower noise power was used in \textbf{Study~II} than in
\textbf{Study~I}
to achieve the same nominal SNR.

Reference IRs employing
the phantom-specific reference AA prefactor maps and power-law exponents
served as
benchmarks for assessing the impact of AA-model mismatch.
The MAP-nIP images in Fig.~\ref{fig:study2-comparison} show similar major vascular patterns for the two reference IRs in both phantoms, although the 2-AA model
yielded higher whole-volume IP NMSEs and lower DSCs across
all three depth ranges (Table~\ref{tab:study2_nmse_dsc}).
The qualitative comparisons in \textbf{Study~I}
and \textbf{Study~II} suggest that, for the
phantoms and imaging conditions considered,
major vascular patterns were more sensitive to simplified SOS modeling than to the
AA modeling mismatch considered in \textbf{Study~II}.

Reference IR using the 2-AA model and fixed exponent provides a benchmark
for evaluating full JR under
the same AA modeling conditions.
As shown in Fig.~\ref{fig:study2-comparison}, full JR yielded
MAP-nIP images
visually comparable to those from this reference IR in both phantoms. As in \textbf{Study~I} (Fig.~\ref{fig:study1-comparison}), full JR recovered
major spatial features of the reference SOS maps, which likely contributed to the observed similarity in the IP images.
As reported in Table~\ref{tab:study2_nmse_dsc}, the DSCs for
full JR were generally close to those for
reference IR employing the 2-AA model, with the largest differences observed in the deep region, where
full JR yielded lower DSCs.
The IP NMSEs, however, were lower with full JR in both phantoms.
Adjusting the SOS distribution to fit the pressure data may have partly compensated for the AA modeling mismatch and contributed to the lower IP NMSEs.

\begin{table}[t]
\centering
\caption{NMSE and DSC comparison of reconstruction methods in \textbf{Study~II}.}\label{tab:study2_nmse_dsc}
\small
\setlength{\tabcolsep}{6pt}
\renewcommand{\arraystretch}{1.15}
\begin{tabular}{ccccccc}
\toprule
& & \multicolumn{2}{c}{NMSE} & \multicolumn{3}{c}{DSC} \\
\cmidrule(lr){3-4}\cmidrule(lr){5-7}
& &  & & \multirow{2}{*}{\makecell{Shallow\\(0--16~mm)}} & \multirow{2}{*}{\makecell{Middle\\(16--32~mm)}} & \multirow{2}{*}{\makecell{Deep\\(32--48~mm)}} \\
&&IP&SOS&&&\\
\midrule
\multirow{2}{*}{\makecell{Ref.\ IR\\(true AA)}}
& D-type & 0.013 & -- & 0.981 & 0.955 & 0.819 \\
& B-type & 0.019 & -- & 0.968 & 0.923 & 0.674 \\
\midrule
\multirow{2}{*}{\makecell{Ref.\ IR\\(2-AA)}}
& D-type & 0.028 & -- & 0.970 & 0.926 & 0.800 \\
& B-type & 0.081 & -- & 0.924 & 0.852 & 0.614 \\
\midrule
\multirow{2}{*}{Full JR}
& D-type & 0.025 & 0.055 & 0.970 & 0.920 & 0.731 \\
& B-type & 0.045 & 0.028 & 0.912 & 0.828 & 0.518 \\
\bottomrule
\end{tabular}
\vspace{2pt}
\begin{minipage}{\textwidth}
\footnotesize
\textit{Note:} The IP TV factor was $a_{\fp_0}=0.8$ for all reconstructions, with $a_{\fc}=0.8$ for full JR.
The reference IR labeled ``true AA'' used the true
AA prefactor map and the phantom-specific power-law exponent used for data generation.
The reference IR labeled ``2-AA''
and full JR used the approximate 2-AA model
and a fixed power-law exponent of 1.2248.
\end{minipage}
\end{table}

\section{Application to \textit{in vivo} 3D breast PACT data}\label{invivo}
Full JR and 2-SOS JR were compared using
an archived \textit{in vivo} 3D breast PACT dataset.
The dataset was acquired from the breast of a patient using a proprietary PACT imaging system developed by TomoWave, Inc. (Houston, TX, USA). The data were originally collected as part of a separate clinical study approved by the Ethical Research Committee at the Third Affiliated Hospital of Sun Yat-Sen University (Guangzhou, China). The raw waveform data were fully anonymized before being provided for the present study.
The raw waveform data were
fully anonymized before this study.
Because the true IP and SOS distributions were unavailable,
the reconstruction results were compared
qualitatively.

\subsection{Experimental setup}\label{real:setup}
\begin{figure}[htbp]\centering
    \includegraphics[width=0.65\textwidth]{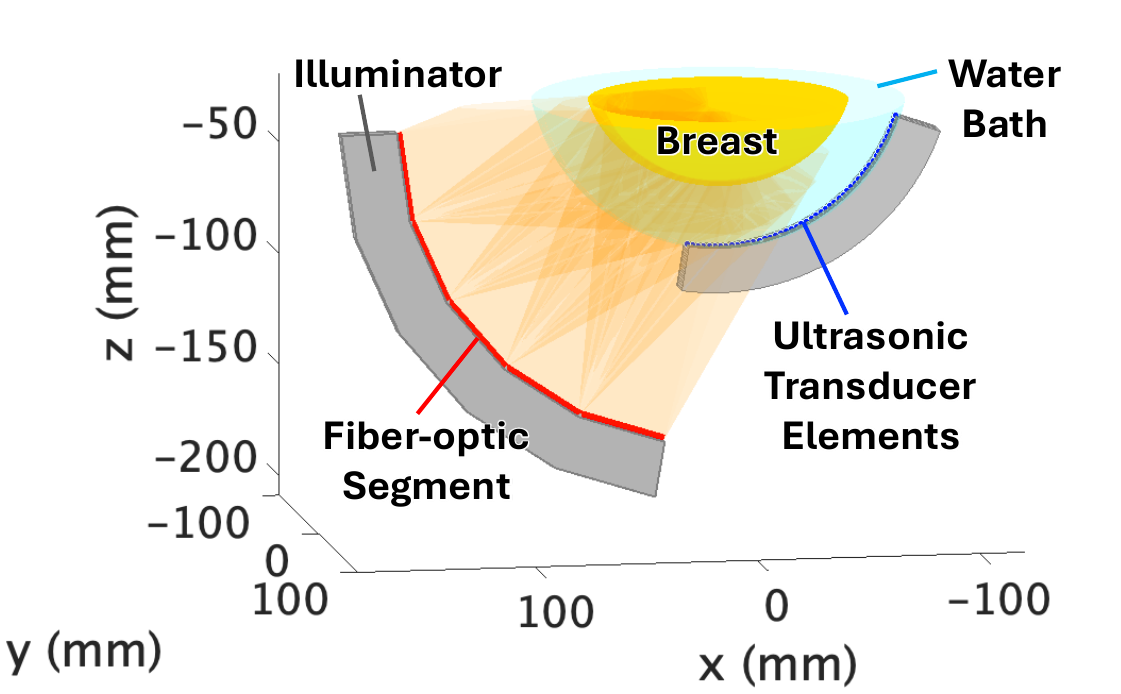}
    \caption{Schematic of the 3D breast PACT imaging system developed by TomoWave, Inc. (Houston, TX, USA). The system features
    an arc-shaped illuminator with five linear fiber-optic segments (red) and an arc-shaped ultrasonic receive array (blue).}
    \label{fig:system}
\end{figure}

Figure~\ref{fig:system} presents a schematic of the imaging system~\cite{oraevsky2018full}, which consisted of an arc-shaped optical illuminator and an arc-shaped ultrasonic receive array.
The illuminator had a radius of 145~mm and spanned a central angle of $80^\circ$.
Five linear fiber-optic segments, each approximately 40~mm long, were positioned along the arc. The receive array had a radius of curvature of 85~mm, with its center of curvature located at the origin of
the imaging coordinate system. The array contained 96 ultrasonic transducer elements uniformly distributed along an
arc spanning approximately $80^\circ$.
Rotational scanning of the array formed a partial spherical detection surface.
Each element had a square active aperture of 1.1~mm~$\times$~1.1~mm and was oriented toward the
center of curvature of the array.

At each fixed azimuthal position of the receive array, the breast was sequentially illuminated from 15 azimuthal positions by rotating
the illuminator
about the $z$-axis in 24$^\circ$ increments, covering the full azimuthal range.
At
each illumination position, a photoacoustic waveform consisting of 1536 samples was recorded by each of the
96 transducer elements
at a sampling rate of \SI{16.667}{MHz}. For each transducer element, the 15 recorded waveforms were averaged to yield a single effective waveform.
The receive array was then rotated about the $z$-axis in 0.9$^\circ$ increments, and this
procedure was performed
at 400 azimuthal receive-array positions spanning a full $360^\circ$ tomographic scan. This
acquisition scheme provided $96 \times 400 = 38{,}400$ nominal transducer locations over a partial hemispherical detection geometry. After excluding three faulty transducer elements,
data corresponding to
$93 \times 400 = 37{,}200$ transducer locations were used for reconstruction.
Unlike the virtual imaging setup, the experimental system employed a uniform emitter density across the five fiber-optic segments. The spatially varying overlap of the
illumination fields from the 15 illumination positions resulted
in stronger effective illumination near the nipple and weaker effective illumination near the chest wall.

\begin{figure}[htbp]\centering
    \includegraphics[width=\textwidth]{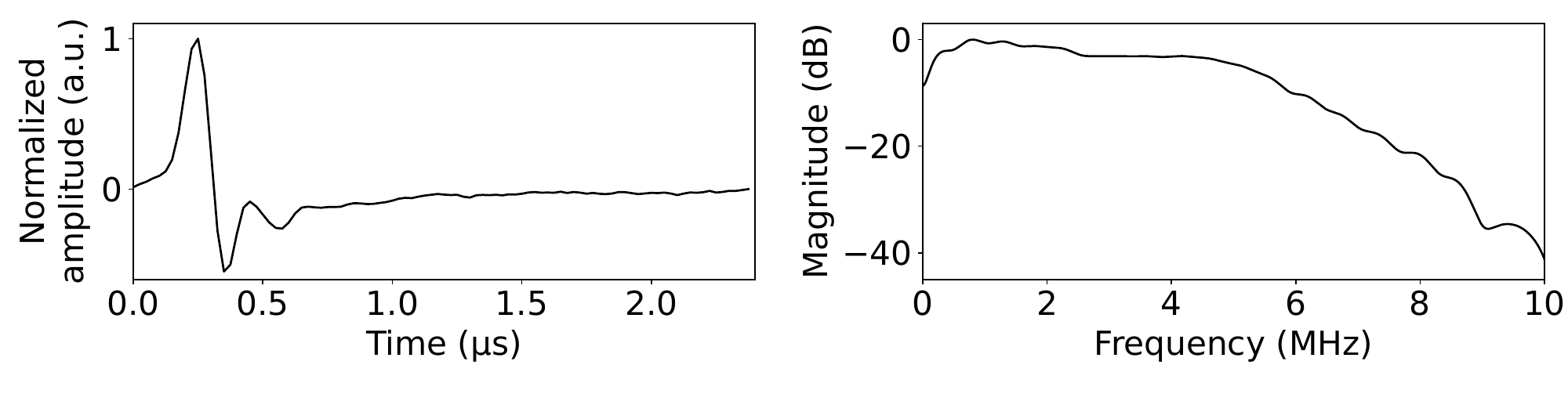}
    \caption{Reference EIR used to model
the fixed receive response.
The time-domain waveform (left) and magnitude spectrum (right) are normalized to their respective maximum magnitudes.}\label{fig:eir}
\end{figure}

\subsection{Image reconstruction}
The receive elements were modeled as point detectors located at their aperture centers. The reference EIR was measured at a sampling rate of \SI{40}{MHz} (Fig.~\ref{fig:eir}), and the measured PACT waveforms were upsampled to the same rate after time alignment and exclusion of early-time samples,
yielding 4,095 samples per trace.
The measurement operator $\vec{M}$ in Eq.~\eqref{eq:DD} included temporal interpolation of
the \textit{k}-PSTD predictions
onto the temporal grid of the upsampled waveforms
and temporal convolution with
the reference EIR~\cite{jeong2026pausct}. The filtered objective function in Eq.~\eqref{eq:data-fidelity} was used without receiver-position-dependent weighting.
Full JR and 2-SOS JR followed the procedures described in Sections~\ref{method:image-recon} and~\ref{ns:comparison-pjr}, respectively.

\subsubsection{Full JR and 2-SOS JR}\label{real:jr}
Both JR methods used a grid-continuation strategy with successively finer
isotropic voxel sizes of \SI{1.6}{mm}, \SI{1.2}{mm}, \SI{0.8}{mm}, \SI{0.6}{mm}, and \SI{0.4}{mm}, followed by separate IP-only refinements on a \SI{0.2}{mm} grid with their respective SOS estimates held fixed, as described in Section~\ref{real:refinement}. The corresponding
time steps for acoustic wave propagation on the
five grids were \SI{0.32}{\micro\second}, \SI{0.24}{\micro\second}, \SI{0.16}{\micro\second}, \SI{0.12}{\micro\second}, and \SI{0.08}{\micro\second}, respectively.
The PML thickness remained fixed at \SI{9.6}{mm} across all grid levels.
Because the receiver locations did not generally coincide with the Cartesian grid points, spatial interpolation was incorporated into the forward and adjoint models implemented using the \textit{k}-PSTD method to account for these off-grid
receiver locations~\cite{wise2019representing}.

On the coarsest grid \SI{1.6}{mm},
the IP estimate was initialized to zero.
The breast region was manually segmented from
a preliminary IP image reconstructed on the \SI{1.6}{mm} grid
using a uniform SOS equal to the measured water-bath SOS of \SI{1515}{\metre\per\second}. The resulting breast mask was resampled onto each JR grid using
nearest-neighbor interpolation in physical coordinates and eroded by \SI{1.6}{mm}, \SI{1.2}{mm}, \SI{1.6}{mm}, \SI{1.8}{mm}, and \SI{2}{mm} at the five successive JR grid levels, respectively. An SOS map was formed by assigning an SOS value of
\SI{1500}{\metre\per\second} within the eroded breast region and the water SOS value outside it.
The resulting map was smoothed using
a Gaussian filter with a standard deviation of \SI{4}{mm}, after which
the water SOS value was restored outside the breast region. This SOS map was used to initialize
full JR, whereas its
spatial mean within the breast region was used as the initial breast SOS value
for 2-SOS JR.

At each grid level, the same zero-phase band-pass finite impulse response filter with a Hamming window was applied to both the measured waveforms and those predicted by the forward model.
The lower cutoff frequency was fixed at \SI{0.15}{MHz}, and the upper cutoff frequencies were \SI{0.45}{MHz}, \SI{0.6}{MHz}, \SI{0.9}{MHz}, \SI{1.2}{MHz}, and \SI{1.8}{MHz} for the five successive grid levels, respectively~\cite{jeong2026pausct}.
For both JR methods, the BB relative tolerances were $10^{-3}$ for IP and $5\times10^{-2}$ for SOS, with iteration limits of 100 per block and 200 for ADMM. The ADMM relative tolerances were $0.03$, $0.03$, $0.02$, $0.02$, and $0.01$, and
the initial penalty parameters ($\beta$) were
$2^{10}$, $2^{11}$, $2^{12}$, $2^{13}$, and $2^{14}$, respectively, for the five grid levels. The initial BB coefficients were
$2\times10^6$ for IP in both methods, $10^8$ for SOS in full JR,
and $10^9$ for the scalar SOS parameter in 2-SOS JR.
Residual balancing was performed using
an imbalance factor of 5 and a penalty update factor of 2,
with $\beta\in[2^{-8},2^{24}]$.
Two intermediate temporal checkpoints were used for SOS gradient computation
on the \SI{0.8}{mm}, \SI{0.6}{mm}, and \SI{0.4}{mm} grids.

\paragraph{\textbf{Object constraints}}
The breast region resampled onto each JR grid was dilated by two voxels, corresponding to dilation distances of \SI{3.2}{mm}, \SI{2.4}{mm}, \SI{1.6}{mm}, \SI{1.2}{mm}, and \SI{0.8}{mm}, respectively. The dilated region was used as the IP support, which lay within the convex hull of the transducer element locations and included a portion of the surrounding water bath. The undilated breast region was used as the SOS support, outside which SOS was fixed to the measured water-bath value.
In both JR methods, the IP values were
constrained to be nonnegative within the IP
support,
and SOS values were bounded between \SI{1350}{\metre\per\second} and \SI{1620}{\metre\per\second}
within the SOS support.

In addition to the support and bound constraints, TV constraints were imposed on both IP and SOS in full JR and on IP only in 2-SOS JR.
For TV computation, IP was expressed in the numerical units used for reconstruction, SOS in \si{\metre\per\second},
and spatial coordinates in meters. Note that the measured amplitudes were not calibrated to physical pressure. For numerical scaling, a normalization constant of 10 was used for each TV constraint, corresponding to
IP and SOS TV weights of
$w_{\fp_0}=w_{\fc}=0.1$. These weights were
held fixed
across all
reconstruction grids.
Because the true IP and SOS distributions were unavailable, the
TV constraint thresholds were selected empirically to retain vascular detail while suppressing noise-induced artifacts.
For the \SI{1.6}{mm}, \SI{1.2}{mm}, \SI{0.8}{mm}, \SI{0.6}{mm}, and \SI{0.4}{mm} JR grids, the IP TV thresholds were set to
$0.2$, $0.25$, $0.3$, $0.35$, and $0.6$, respectively for both JR methods.
The corresponding SOS TV thresholds for full JR were $0.25$, $0.3$, $0.4$, $0.5$, and $0.6$, respectively.
\par

\paragraph{\textbf{AA modeling}}
As in the virtual imaging studies, a fixed 2-AA model and a fixed power-law exponent of 1.2248
were employed in
both JR methods.
On the five JR grids, the SOS support was eroded by \SI{1.6}{mm}, \SI{1.2}{mm}, \SI{1.6}{mm}, \SI{1.8}{mm}, and \SI{2}{mm},
respectively, to define the interior AA region.
The AA prefactors assigned inside and outside this region were 0.61 and 0.0022~$\mathrm{dB}\,\mathrm{MHz}^{-\gamma}\,\mathrm{cm}^{-1}$, respectively. The resulting map was smoothed using
a Gaussian filter with a standard deviation of \SI{4}{mm}, after which the AA prefactor of water
was restored outside the SOS support. For the
final IP-only refinement, the AA prefactor map from the \SI{0.4}{mm} JR grid was
interpolated onto the finer grid,
with the AA prefactor of water
maintained
outside the
SOS support on that grid.

\subsubsection{Subsequent IP-only refinement}\label{real:refinement}
Following JR on
the \SI{0.4}{mm}
grid,
a separate IP-only reconstruction
was performed on a \SI{0.2}{mm} grid for each JR method. The IP estimates from both JR methods and the SOS estimate from full JR were
upsampled by trilinear interpolation in physical coordinates with constant-background extension and projected onto their respective fine-grid support and bound constraint sets. The resulting IP estimates were used to initialize the corresponding IP-only reconstructions. For 2-SOS JR, the estimated scalar SOS was assigned throughout the fine-grid SOS support. In
both methods, SOS outside the support was fixed to the water value.
The resulting SOS maps, AA prefactor map, and power-law exponent were held fixed throughout IP-only
refinement.

The IP refinement followed the IP-only reconstruction procedure described in Section~\ref{ns:comparison-ref}. The
BB and ADMM relative tolerances were
$10^{-3}$
and
$0.01$, with
iteration limits of
100
and 200, respectively.
The initial BB coefficient was
$2\times10^6$, and the initial penalty parameter was
$2^{14}$. The TV normalization constant remained fixed at
10, and the normalized IP TV threshold was set to 1.4. The
support regions
were
resampled from the \SI{0.4}{mm} grid
without additional
dilation, and the AA map was interpolated from the same grid.

On the \SI{0.2}{mm} grid, the time step for acoustic wave propagation was \SI{40}{ns}.
Both IP-only reconstructions
used the same measurement data and receive model as in JR.
A zero-phase
FIR band-pass filter with a Hamming window and lower and upper cutoff frequencies of \SI{0.15}{MHz} and \SI{3.5}{MHz}, respectively, was applied to both the measured waveforms
and those predicted by the forward model.
\par

\subsection{Visualization of IP distributions} \label{real:visualization}

For whole-breast visualization,
the refined
IP image from full JR was normalized by an effective fluence map estimated from an intermediate full-JR reconstruction using empirical illumination and depth corrections~\cite{park2022normalization}. The resulting fluence-normalized IP volume was used to generate the whole-breast projection.
Four $15\times15\times15$~mm$^3$ regions centered approximately \SI{10}{mm} below the breast surface were displayed without fluence normalization. Voxels within \SI{4}{mm} of the surface were excluded from visualization. For
each region, the 99.995th percentile of the
IP values at the remaining voxels from full JR was used as
the common upper display limit for both methods. The whole-breast and regional projections were displayed using
a common depth scale of \SIrange{0}{22}{mm}, with depth measured from the boundary of the manually segmented breast mask.

\begin{figure}[htbp]\centering
    \includegraphics[width=\textwidth]{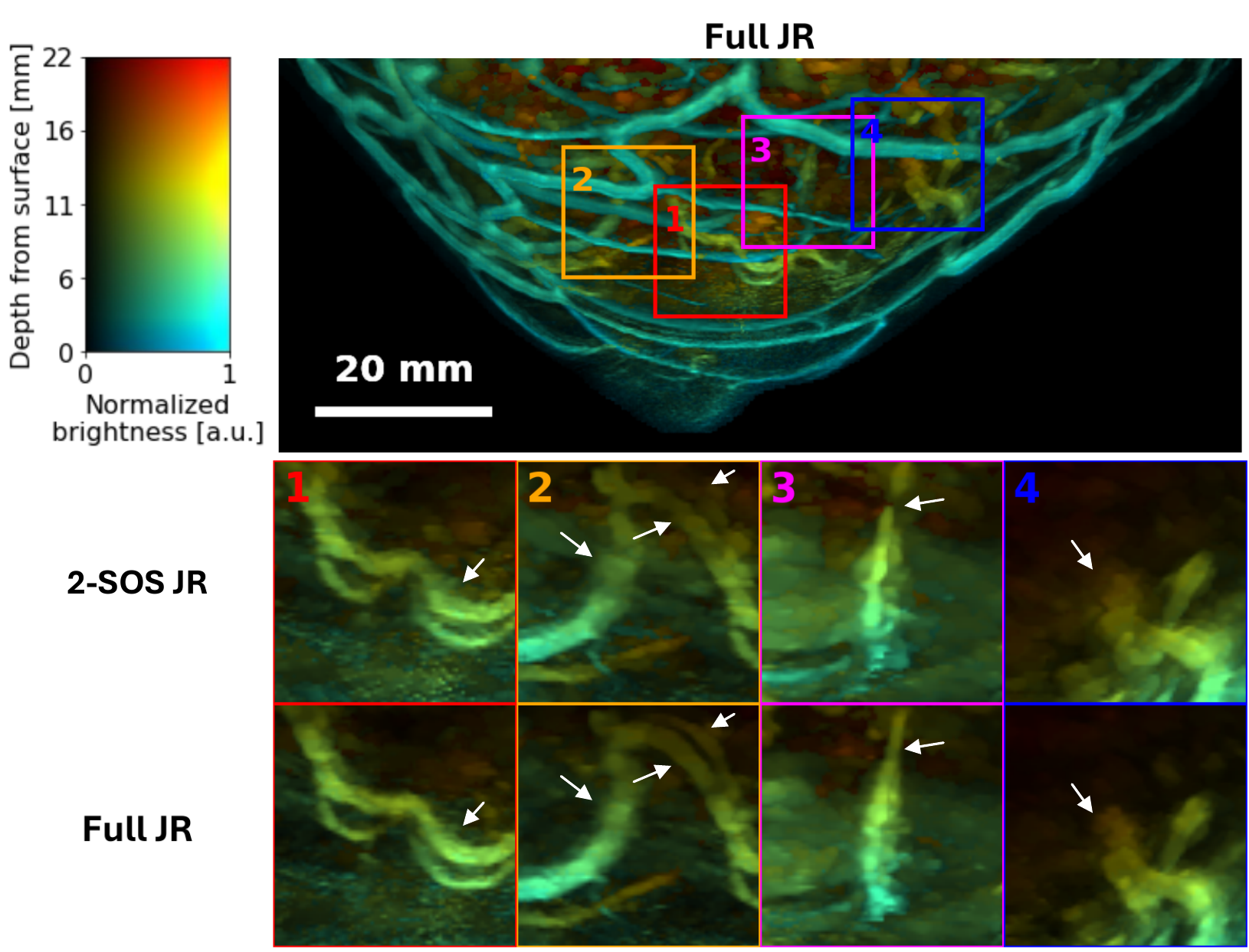}
    \caption{Comparison of IP images obtained from the archived \textit{in vivo} breast PACT dataset after IP-only refinement on the \SI{0.2}{mm} grid.
    The upper panel shows the
    whole-breast MAP-nIP image from full JR, with depth encoded by color.
    For each of the four enlarged regions, the IP images from
    2-SOS JR and
    full JR are shown in the upper and lower rows, respectively, using
    a common upper display limit.
    Arrows indicate
    locations where vascular branches appear sharper, vessel segments appear more continuous, or connecting branches are more clearly visible with full JR.}
    \label{fig:real-comparison}
\end{figure}

\subsection{Experimental results}

Figure~\ref{fig:real-comparison} presents the whole-breast MAP-nIP image obtained with full JR, together with enlarged MAP images of four selected local regions from the \SI{0.2}{mm} IP refinements based on 2-SOS JR and full JR. All images were visualized as described in Section~\ref{real:visualization}.
The two JR methods yielded
similar overall vascular patterns in the four selected regions. At the locations indicated by arrows, the IP images from full JR exhibit
improved vessel definition relative to those from 2-SOS JR. With full JR, several
vascular branches appear
sharper, some vessel segments that appear discontinuous in the 2-SOS JR images exhibit greater continuity, and
connecting branches that are indistinct in the
2-SOS JR images are more clearly visible.

\begin{figure}[htbp]\centering
    \includegraphics[width=\textwidth]{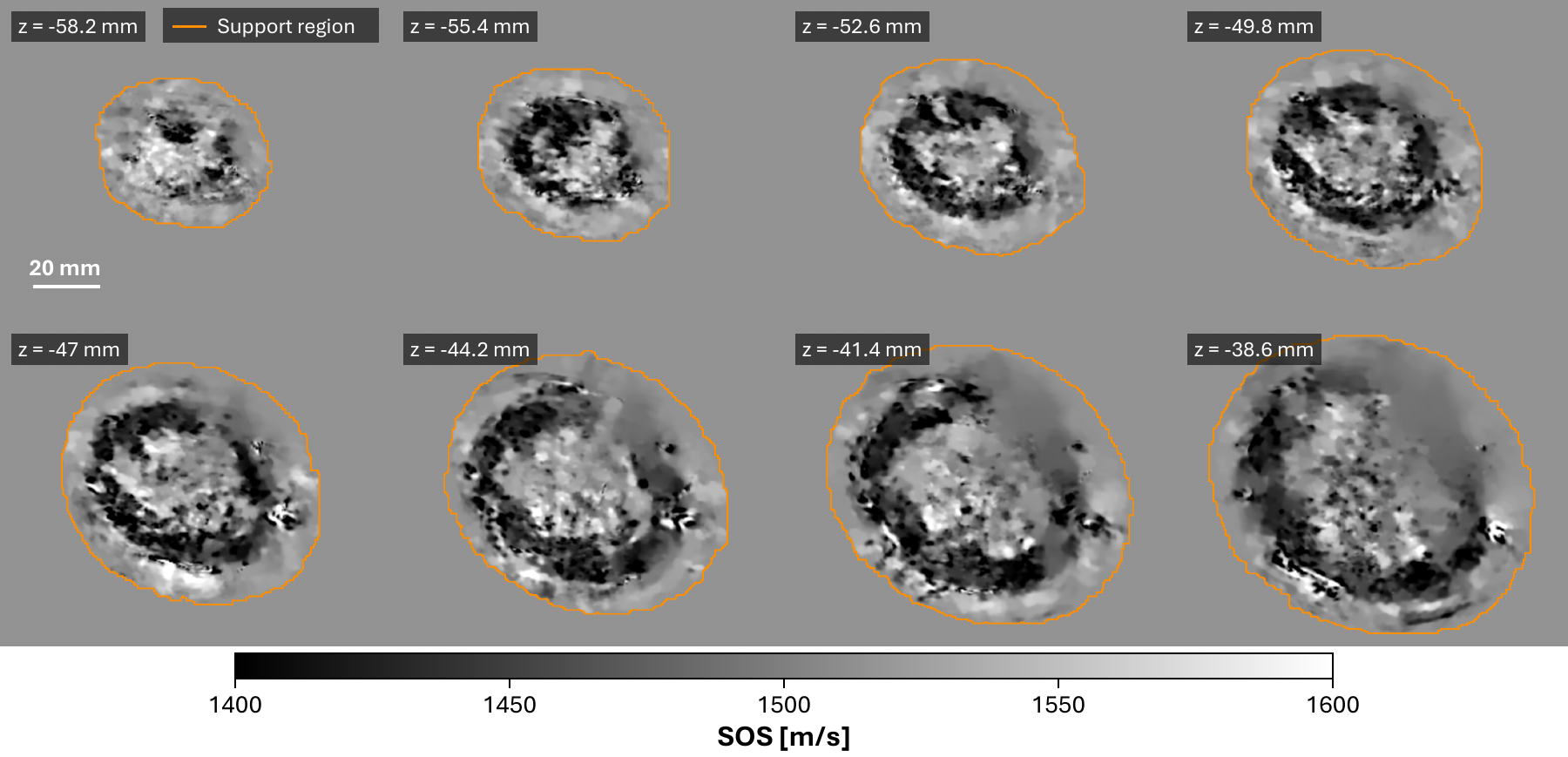}
\caption{SOS distribution estimated by
full JR, interpolated onto the \SI{0.2}{mm} grid and held fixed for the IP refinement used to generate the corresponding IP images in Fig.~\ref{fig:real-comparison}. Eight cross-sectional $x$--$y$ slices are shown at $z=-58.2$, $-55.4$, $-52.6$, $-49.8$, $-47.0$, $-44.2$, $-41.4$, and $-38.6$~mm.
The orange contours indicate the boundary of
the SOS support. Regions of relatively low SOS surround portions of the interior with higher SOS values.}\label{fig:3djr_real_sos}
\end{figure}

Figure~\ref{fig:3djr_real_sos} presents cross-sectional slices of the SOS distribution estimated by full JR and held fixed during the \SI{0.2}{mm} IP refinement. The scalar SOS estimated by 2-SOS JR was \SI{1484.3}{\metre\per\second}.
While the two-region model can account for
the bulk
SOS difference between the breast and the surrounding water,
full JR can additionally account for spatial variations in SOS
within the breast. The improved vessel definition observed in the IP images from full JR may reflect more effective compensation for acoustic aberrations induced by such variations. However, the
respective contributions of SOS estimation and IP regularization to this improvement were not isolated for this dataset.
A thin outer boundary surrounding the low-SOS region may correspond to the skin. The apparent breast boundary lies within the prescribed SOS support region indicated by the orange contours. Adipose and fibroglandular tissues generally exhibit relatively low and high SOS values, respectively. In the first five slices, corresponding to $z\leq-47$~mm,
broad regions of relatively low SOS are interspersed with localized regions of higher SOS. This pattern is qualitatively consistent with the expected spatial distribution of adipose and fibroglandular tissues within the breast.

The spatial features in the estimated SOS distribution
become less well defined in the last three slices, corresponding
to $z\geq-44.2$~mm.
The outer boundary of the low-SOS region appears partially disrupted, and the higher-SOS features in the interior appear less distinct. This loss of detail may reflect the lower IP amplitudes associated with weaker illumination near the chest wall, as described in Section~\ref{real:setup}. Lower IP amplitudes result in
weaker contributions to the measured pressure data, potentially limiting the
information available for estimating local SOS variations.

The extent
of the differences between the IP images from full JR and 2-SOS JR, as well as
the relative vascular contrast, varied between the experimental and virtual imaging results (\textbf{Study~I}). These differences may partly arise from differences in the imaging systems and object properties between the two settings. In particular, the virtual imaging study employed relatively uniform incident illumination over the breast surface to facilitate controlled comparison of the reconstruction methods, whereas the experimental data were acquired under more spatially nonuniform illumination. The resulting spatial variation in IP amplitudes may affect the ability to jointly estimate IP and SOS from the measured data. Consequently, the benefits of accounting for spatial variation in SOS
may be less apparent in the reconstructed IP images in regions with low IP amplitudes.

\section{Discussion}\label{discussion}
This study extended the constrained JR approach previously investigated for 2D PACT~\cite{jeong2025revisiting} to fully 3D imaging and demonstrated its application to experimental \emph{in vivo} breast PACT data.
The virtual imaging studies showed that
constrained JR could jointly estimate
IP distributions and spatially varying SOS from
PACT measurements alone, without requiring prior knowledge of SOS heterogeneity from an adjunct modality such as USCT.
Although the SOS estimates were quantitatively compared with the ground truth, the
primary objective of SOS estimation in PACT image reconstruction in this study
was to account for
acoustic heterogeneity to enable
accurate IP reconstruction rather than to provide
quantitative maps of tissue composition.
Comparisons with
reference IRs indicated
that incorporating the estimated spatial variations in SOS into IP reconstruction facilitated
compensation for SOS-induced aberrations under the evaluated conditions.

The virtual imaging results were obtained under several conditions that may
limit their generalizability. Only two testing NBPs were evaluated, and both the calibration and testing phantoms were generated using
the same NBP framework. In addition, for each test phantom, a single
noise realization was scaled to achieve the two SNR levels.
The support constraints and finest-grid TV weights also relied on information from
the testing phantoms.
In particular, the TV thresholds were chosen from a small set of multiples of the filtered reference TV norms. The choice
of $(a_{\fp_0},a_{\fc})=(0.8,0.8)$ for the representative figures and \textbf{Study~II} was
empirical
and does not establish a general threshold-selection rule.
These conditions enabled controlled comparisons but do not establish performance across a broader anatomical population or determine how the constraints should be selected from measured data.
\par

The virtual imaging studies also simplified several factors relevant to experimental PACT.
The noise model was limited to additive white Gaussian noise, and
neither the SIR nor
a band-limited EIR was modeled. Consequently,
the effects of finite receiver apertures and limited receiver bandwidth
on SOS estimation were not examined.
The illumination pattern was also designed to provide
approximately uniform incident fluence over the breast surface, reducing regions of weak IP amplitude caused by locally reduced
illumination.
These simplifications helped isolate differences attributable to
the reconstruction methods. Further studies are needed to determine how these factors affect the robustness of constrained JR under more realistic measurement conditions.

The application to archived \textit{in vivo} breast PACT data further demonstrated the feasibility of applying
constrained 3D JR
to measured waveforms. Unlike the virtual imaging studies, however, this application involved uncertainties in acquisition geometry and acoustic-response modeling whose individual effects were not isolated.
Receiver positions were specified based on
the prescribed array geometry and the assumption of rigid rotation about the $z$-axis. Residual position errors could
arise from array tilt or misalignment, but
their magnitudes were not established.
Residual EIR mismatch could
also affect reconstruction, while the
point-detector approximation neglected
the SIR associated with the finite receiver apertures.
The limited low-frequency sensitivity of the receive response and the lower cutoff of the band-pass filter may have reduced the sensitivity of the measured data to SOS variations and increased susceptibility to cycle skipping.
Because the effects of these uncertainties and modeling approximations
were not independently characterized
and no reference standard was available, the \textit{in vivo} results
should be interpreted
as a
demonstration of the applicability of constrained 3D JR to
measured data rather than as a quantitative validation of IP or SOS estimation accuracy.
Future studies should evaluate the effects of geometric calibration errors, acoustic-response mismatch, and limited frequency sensitivity, both individually
and in combination, to establish the
modeling accuracy required for stable SOS estimation and accurate IP reconstruction.

\section{Conclusions}\label{conclusions}
In this work, the constrained JR approach previously investigated for 2D PACT was extended to fully 3D imaging, enabling joint estimation of the IP distribution and spatially varying SOS using support, bound, and TV-norm constraints.
Virtual imaging studies employing anatomically realistic 3D NBPs demonstrated that
full JR
recovered the dominant spatial variations in breast SOS and yielded
more accurate IP estimates
with better vessel definition at depth than reconstructions that assumed a uniform SOS throughout the imaging domain or within the breast. The IP images obtained with full JR were comparable to those reconstructed
using the known heterogeneous SOS distributions.
Application to an archived 3D \textit{in vivo} breast PACT dataset showed that some vessels appeared sharper and more continuous in the IP images from
full JR than in those from
2-SOS JR. These findings suggest that constrained JR using PACT measurements alone may improve IP image quality in 3D breast PACT.

\section*{Data availability statement}
Data supporting the findings of this study are not publicly available.

\section*{Acknowledgements}
This work was supported in part by National Institutes of Health, United States grants EB031585, EB034261, and UG3DA065155. The authors thank Drs. Ren Jie and Tinhui Yin for recruiting patients and overseeing the imaging procedures in the separate clinical study that collected the archived PACT data used in the present work.

\section*{Declaration of generative AI and AI-assisted technologies in the manuscript preparation process}
OpenAI ChatGPT was used during manuscript preparation to support structural review and language refinement.
All AI-assisted suggestions were critically evaluated, verified, and revised by the authors.
Full responsibility for the content of the manuscript is retained by the authors.

\end{document}